\documentclass[aps,prd,reprint,showkeys,superscriptaddress,nofootinbib,amsmath,amssymb,floatfix]{revtex4-2}
\usepackage{graphicx}
\usepackage{xcolor}
\definecolor{navy}{rgb}{0.08,0.22,0.42}
\usepackage[colorlinks=true,citecolor=navy,linkcolor=navy,urlcolor=navy]{hyperref}
\newcommand{\kb}{\bar K N}
\newcommand{\ps}{\pi\Sigma}
\newcommand{\MeV}{\,\mathrm{MeV}}
\newcommand{\GeV}{\,\mathrm{GeV}}
\newcommand{\dd}{\mathrm{d}}
\newcommand{\im}{\operatorname{Im}}
\newcommand{\re}{\operatorname{Re}}
\newcommand{\tr}{\operatorname{tr}}
\newcommand{\diag}{\operatorname{diag}}
\definecolor{teal}{rgb}{0.0,0.38,0.40}
\definecolor{rust}{rgb}{0.73,0.22,0.08}
\definecolor{pale}{rgb}{0.86,0.93,0.94}
\definecolor{gridgray}{rgb}{0.77,0.80,0.82}
\definecolor{lowband}{rgb}{0.76,0.90,0.89}
\definecolor{midband}{rgb}{0.91,0.94,0.95}
\definecolor{highband}{rgb}{0.99,0.87,0.73}
\newcommand{\gapbar}[1]{{\color{teal}\rule[0.45pt]{#1pt}{4pt}}}
\newcommand{\bd}{\boldsymbol d}
\newcommand{\bv}{\boldsymbol v}
\newcommand{\bu}{\boldsymbol u}
\newcommand{\Amp}{\mathcal T}
\newcommand{\Oc}{\mathrm{O}_c}
\newcommand{\etal}{\textit{et al.}}
\newcommand{\Dpole}{\mathcal D}
\newcommand{\Lchi}{\Lambda_\chi}
\newcommand{\SigE}{\Sigma_E}
\newcommand{\Tth}{E_{\rm th}(\ps)}
\newcommand{\cB}{\mathcal B}
\newcommand{\Mmat}{\mathcal M_q}
\hypersetup{pdftitle={Lattice spectra on two quark-mass lines do not fix the flavor assignments of the Lambda(1405) poles},pdfauthor={Angela Kim and Sanghoon Kim},pdfkeywords={Lambda(1405), flavor SU(3) symmetry, coupled-channel scattering, lattice QCD, finite-volume spectra, exceptional points}}
\begin{document}
\title{Lattice spectra on two quark-mass lines do not fix the flavor assignments of the \texorpdfstring{$\Lambda(1405)$}{Lambda(1405)} poles}
\thanks{S.K. acknowledges support from the ANCHOR program through the Gyeongbuk ANCHOR CENTER, funded by the Ministry of Education (MOE) and Gyeongsangbuk-do, Republic of Korea (No.~\mbox{2026-ANCHOR-15-104}).}
\author{Angela Kim}
\email{skyung0801@gmail.com}
\affiliation{Department of Physics, Harvard University, Cambridge, Massachusetts 02138, USA}
\author{Sanghoon Kim}
\affiliation{Department of Computer Education, Gyeongkuk National University, Andong 36729, South Korea}
\begin{abstract}
Lattice spectra along two lines in the quark-mass plane leave open which of the two $\Lambda(1405)$ poles becomes a flavor singlet.
We construct two interactions whose scattering amplitudes agree at every energy on the symmetric line and on the line through the physical and D200 masses.
A small change of the derivative couplings away from the lines moves a double pole across the chosen path, so the broader physical pole reaches a singlet in one case and an octet in the other.
Including crossed baryon exchange and $\pi\pi\Lambda$ states in the box gives $\chi^2_{14}=16.11$ for fourteen correlated D200 energies in both cases, although the D200 resonance is about three times as wide as in the BaSc analysis.
A scan of masses and volumes suggests including $(m_\pi,m_K)=(270,515)\MeV$ at $L=6$ fm in a joint fit, where the two fixed interactions predict ground levels $2.6$--$2.7\MeV$ apart.
\end{abstract}
\maketitle

\section{Introduction}\label{sec:introduction}
Two poles contribute to the $\Lambda(1405)$ signal. The broader one couples strongly to $\ps$, while the narrower one lies near the $\kb$ threshold \cite{OR,OOM,Jido,HJ,HN,Mai,PDG}. The strange magnetic form factor \cite{Hall} and constraints from other scattering channels \cite{LuCC} probe the resonance near the physical masses. Its flavor assignment poses a different question from that of the microscopic baryon wave function \cite{HJ,Baek}. When the light and strange quark masses become equal, which physical pole reaches the flavor singlet?

Jido \etal{} traced the two poles to a singlet and an octet \cite{Jido}. The assignment depends on how the amplitudes evolve with the quark masses. Bruns and Ciepl\'y examined the motion on different sheets as the thresholds approach one another \cite{BC}, and Guo \etal{} found that next-to-leading-order interactions could reverse the assignment \cite{Guo}. Recent studies constrain this evolution with lattice spectra \cite{Ren,Z,Pitt,Xie}. Along a line of fixed quark-mass trace, Zhuang \etal{} obtained similar assignments at two orders \cite{Z}.

The available inputs pick out two lines. One joins the physical point, where scattering and kaonic hydrogen constrain the amplitude, to the D200 lattice ensemble. At $m_\pi\simeq204\MeV$ on D200, BaSc found a virtual state near the $\ps$ threshold and a resonance below the $\kb$ threshold \cite{Ba,Bb,Skinner}. The second line has equal quark masses. On this line the C103 calculation of Suarez Sucunza \etal{} resolved a singlet and two octet levels below threshold, with the singlet lowest \cite{Su}. Murakami and Aoki reported a separate HAL QCD study of the symmetry channels in conference proceedings \cite{MA}.

Because neither spectrum records how the poles travel between the two ensembles, we ask what one could infer even with the amplitude known on both entire lines. A contact term that vanishes there can move the point where two poles meet. Moving this point across a fixed path reverses the assignments. The mechanism is the square-root singularity of an exceptional point in scattering \cite{Kato,Heiss,EP,OP}. We first follow a closed path to check that the poles exchange, then follow an open path to identify their multiplets.

\paragraph{Scope.}
We track poles in the isospin limit and include charge splittings in the physical scattering data. The box calculation includes the positive-energy crossed octet graph, its accompanying self-energy and a restricted set of three-particle interactions. We omit general three-particle rescattering and explicit decuplet exchange. We explored the locations of the double poles, the mass paths and the restrictions at C103 during the analysis, so changes in residual sums compare particular fits without assigning a statistical significance to exchange. The distinction between a fit to the selected levels and its continuation to the D200 resonance is central to the interpretation.

\section{A coupling that vanishes on two mass lines}
\label{sec:two}
Consider the four $I=0$ channels $\ps,\kb,\eta\Lambda,K\Xi$ in the $J^P=1/2^-$ wave. We allow the four derivative couplings $\bd=(d_1,\ldots,d_4)^T$ of the meson-baryon contact interaction to depend on the quark masses. Table~\ref{tab:keys} lists the mass points. We draw the paths in meson masses $\bu=(m_\pi,m_K)$ and define the lines in quark masses.

Take $m_u=m_d=m_l$ and introduce the dimensionless variables
\begin{align}
 \Mmat &= \frac{2B_0}{\Lchi^2}\diag(m_l,m_l,m_s),&
 \Lchi&=0.8\GeV,\nonumber\\
 \tau &=\tr\Mmat,& \delta&=(\Mmat)_{33}-(\Mmat)_{11}.
\end{align}
\begin{table}[t]
\caption{Mass points and conventions. The mass pairs are $(m_\pi,m_K)$ in MeV. The two signs label interactions. The last two entries describe alternative interpolations of single-hadron inputs.}
\label{tab:keys}
\begin{ruledtabular}
\begin{tabular}{ll}
Symbol & Meaning\\\hline
$\bu_{\rm P}$ & Physical point $(138.04,495.65)$\\
$\bu_{\rm D}$ & D200 $(203.64,486.38)$\\
$\bu_{\rm C}$ & C103 $(713.42,713.42)$\\
$\bu_{\rm S}$ & Symmetric endpoint $(418.65,418.65)$\\
$z=M-i\Gamma/2$ & Pole energy in the c.m. frame\\
$E_n(L)$ & Real energy in a box of side $L$\\
$-$ and $+$ & Signs of the term in Eq.~(\ref{eq:pair})\\
\emph{Loop} & Polynomial fit with fixed loop functions\\
\emph{Poly} & Polynomial fit alone
\end{tabular}
\end{ruledtabular}
\end{table}

Here $B_0$ is the leading meson mass parameter. The trace $\tau$ measures the average mass up to a normalization, and $\delta$ measures flavor breaking. Appendix~\ref{app:mass} gives the conversion from meson masses. Flavor symmetry means $\delta=0$. The other line passes through the physical point and D200,
\begin{equation}
 F(\tau,\delta)=\tau+\xi\delta-\alpha=0,
 \label{eq:line}
\end{equation}
where $\xi=(\tau_{\rm D}-\tau_{\rm P})/(\delta_{\rm P}-\delta_{\rm D})\simeq0.09983$ and $\alpha=\tau_{\rm P}+\xi\delta_{\rm P}\simeq0.69518$.

The simplest change we need is a product of factors that vanish on the two lines,
\begin{align}
 \mathcal P_8&=\tfrac{2}{3}\delta^2 F(\tau,\delta),\label{eq:null}\\
 \bd_\pm&=\bd_0\ \pm\ \frac{\bv}{\Lchi}\,\mathcal P_8 .
 \label{eq:pair}
\end{align}
All other couplings and masses are common to the two signs. On either line the kernels agree entry by entry. It follows that the two interactions give the same box energies for every $L$ and the same scattering amplitudes, poles and residues in a fixed channel basis. This is stronger than spectral equivalence alone, since a channel rephasing can preserve the spectrum of a single partial wave \cite{Osign}, whereas relative signs between partial waves can enter interference observables \cite{BCJ}.

To see why the factor $\delta^2$ appears, write $I_n=\tr(\Mmat^n)$. The squared length of the traceless part of $\Mmat$ is $I_2-\tau^2/3=2\delta^2/3$. Thus the normalization in Eq.~(\ref{eq:null}) gives
\begin{align}
 \mathcal P_8={}&(I_2-\tau^2/3)(\tau-\alpha)\nonumber\\
       &+3\xi(I_3-\tau I_2+2\tau^3/9).
 \label{eq:inv}
\end{align}
A singlet cannot be linear in the traceless mass insertion because its trace is zero. After the terms that depend on $\tau$ alone vanish on the symmetric line, the most general singlet polynomial through cubic order is $\delta^2(c_0+c_1\tau+c_2\delta)$. Its zeros at the physical and D200 masses fix the last factor up to normalization. This uniqueness holds within the singlet polynomials multiplying a given derivative coupling. Each mass insertion counts as two soft powers, so the change to a second-order vertex starts at order $p^6$ and ends at $p^8$ before iteration \cite{Jiang}.

The size of the change matters because the equality on the two lines follows by construction. For the central fit $\Oc$ introduced in Sec.~\ref{sec:d200}, the Euclidean norm of $\bd_+-\bd_-$ at $(190,485)\MeV$ is $0.00239\GeV^{-1}$, or $0.158\%$ of $\|\bd_0\|=1.514\GeV^{-1}$. At $(270,515)\MeV$ it is $0.0234\GeV^{-1}$, or $1.63\%$ of the common coupling. In units of $1/\Lchi$ the two differences are $0.19\%$ and $1.87\%$. Even along the open path of Eq.~(\ref{eq:path}) with $h=5.35\MeV$, the largest relative difference sampled at 10001 equally spaced values of $t$ is $0.220\%$. The small numbers characterize this path near a fitted double pole. They give no estimate of the truncation error of the chiral expansion.

\section{The scattering amplitude and the box}
\subsection{Exchange and the three-particle threshold}
The lowest D200 level at rest, $1374.3\MeV$, lies just below the upper end of the crossed $\Lambda$ cut in the closed $\eta\Lambda$ channel. Projecting the on-shell exchange graph onto an $S$ wave produces a logarithm with a branch point at $\sqrt{M_\Lambda^2+2m_\eta^2}=1375.1\MeV$. Using that logarithm directly at a real box energy can give a complex interaction. At the other end of the spectrum the fourth rest level lies above the $\pi\pi\Lambda$ threshold of $1540.2\MeV$.

Both processes involve a baryon propagating with two mesons. If the baryon emits a meson in the presence of a spectator, the energy denominator is
\begin{equation}
 \Delta_3=E-\omega_i(\mathbf p)-\omega_j(\mathbf k)
               -E_a(\mathbf p+\mathbf k),
 \label{eq:den}
\end{equation}
where $\omega_i$ and $E_a$ are the relativistic meson and baryon energies. If the baryon absorbs the original spectator, the graph describes exchange. If it reabsorbs the emitted meson, the graph dresses the propagator. We sum both contributions over discrete momenta before projecting onto a cubic representation. The two spectator choices interfere for identical pions.

This treatment follows the momentum-space approach to finite-volume scattering \cite{LiBox,YuBox}. The relation of one-particle exchange to three-particle propagation is also central to recent quantization conditions \cite{BHS23,HRLS,RH,RBHJ,BRD}. Our model keeps the spin and flavor dependence of the positive-energy intermediate baryon. Appendix~\ref{app:dynbox} specifies the vertices, subtractions and box normalization.

\subsection{Levels and poles from the same interaction}
Let $V$ be the short-range meson-baryon interaction. Its leading term is the Weinberg--Tomozawa interaction. The remaining terms include explicit flavor breaking, the derivative couplings of Eq.~(\ref{eq:pair}) and fourth-order contact terms (Appendix~\ref{app:kernel}). For contact scattering alone the amplitude obeys $T=V+VGT$, where $G$ is the diagonal meson-baryon loop. We use $G_i(M_N)=0$ and $\im G_i(E+i0)=-q_i/(8\pi E)$ for an open channel of momentum $q_i$ \cite{OOR,BNW,Oller,Guo}.

In the presence of exchange, the two particles can scatter several times between contacts. Denote this dressed loop by $\Gamma_L$. With $A_L$ the inverse propagator including exchange, $B_L$ the coupling to the contact vertices, and $T_0$ the subtraction, it reads
\begin{equation}
 \Gamma_L=T_0+B_L^\dagger A_L^{-1}B_L.
 \label{eq:loopbox}
\end{equation}
The box energies follow from
\begin{equation}
 \det\begin{pmatrix} A_L & B_L\\
             V B_L^\dagger & 1-VT_0\end{pmatrix}=0.
 \label{eq:secular}
\end{equation}
Away from zeros of $\det A_L$ this determinant equals $\det A_L\det(1-V\Gamma_L)$. Keeping the full matrix avoids mistaking a pole of the reduced loop for a level. In moving frames we include short-range $P$ waves with $J=1/2,3/2$ in $\ps$ and $\kb$. They decouple from the negative-parity $S$ wave in infinite volume.

Replacing sums by integrals gives $\Gamma_\infty$. Near the two poles, the exchange contribution by itself is regular. The pole equation and the additional condition for two poles to meet at $z_*$ are
\begin{align}
 \Dpole(z)&=\det[1-V(z)\Gamma_\infty(z)]=0,\label{eq:pole}\\
 \partial_z\Dpole(z_*)&=0.\label{eq:double}
\end{align}
We follow the sheet reached by crossing the $\ps$ cut alone, including when $\re z$ passes the $\kb$ threshold. The three-particle cut stays on its physical branch. We check the order of the pole in the scattering amplitude as well as the order of the zero in Eq.~(\ref{eq:pole}).

\subsection{Inputs and fit}
The physical constraints are the kaonic hydrogen shift and width, three branching ratios and two cross sections. At C103 we match the central values of the three levels in a $4.128$ fm box, $2136.2$, $2206$ and $2261\MeV$ \cite{Su}. On D200 we retain the virtual state at $1392\MeV$ and fit the position of the resonance. The virtual state is a constraint inferred from the same spectrum \cite{Bb}. We give it no additional statistical weight.

The D200 box has $L=4.0512$ fm. For $\mathbf P=2\pi\mathbf n_{P}/L$ and $\mathbf n_{P}^2=0,1,2,3$ the common set contains $3,4,3,4$ levels, respectively. Adding the fourth rest level gives the fifteen levels used in the BaSc $S$-wave analysis. We add five more energies to constrain the $P$ waves. These are the first excitation in $G_{1g}(0)$ and the lowest two levels in each of $F_1(3)$ and $F_2(3)$. The latter two representations have equal energies in the model. The fit retains their measured correlations.

For each of the 800 public samples \cite{Skinner} we subtract the free two-particle energy computed with the masses on that sample. Let $\SigE$ be the sample covariance of these shifts. At fixed input masses the free energies cancel in the residuals. For any subset of $n$ levels we quote
\begin{equation}
 \chi_n^2=\Delta E_n^T(\SigE)_{nn}^{-1}\Delta E_n,\qquad
 \Delta E_n=E_n^{\rm th}-E_n^{\rm lat}.
 \label{eq:cost}
\end{equation}
We take the submatrix before inversion. Thus $\chi^2_{14}$ always refers to the same fourteen levels, even when twenty enter the fit.

The pole paths use continuum masses and absolute decay constants. We fit these quantities in two ways, denoted by \emph{Loop} and \emph{Poly} in Table~\ref{tab:keys}. Both use the same single-hadron data, including $f_\pi$ and an octet decay constant in addition to $f_K/f_\pi$. The two lattice spectra use their own masses and a common spacing correction
\begin{equation}
 \bd(a)=\bd(0)+\Lchi a^2\boldsymbol\omega,\qquad
 |\omega_j|\le1.
 \label{eq:spacing}
\end{equation}
The spacings are $0.0633$ fm on D200 and $0.086$ fm on C103. With only one spacing at each mass, a change in the mass dependence can mimic a spacing correction. In our central fit $\omega_2=-0.999991$ lies within $10^{-5}$ of its lower limit. Appendix~\ref{app:spacing} shows what changes if this limit is relaxed.

We fit the common part $\bd_0$ with a double pole at $(190,485)\MeV$ on \emph{Loop}, the lowest $\chi^2_{14}$ among the twelve trial masses in Fig.~\ref{fig:scan}(a). With the pole energy free, we solve Eqs.~(\ref{eq:pole}) and (\ref{eq:double}) for this common interaction. We then add the two opposite shifts in Eq.~(\ref{eq:pair}) to move the double pole away from this target. The data and the quadratic penalty have the same values for the two signs. Appendix~\ref{app:fit} gives the fit function and constraints.

\section{The D200 spectrum and resonance}
\label{sec:d200}

\subsection{A physical-sheet check at C103}
Our first fit, O, describes the selected D200 levels but develops an unphysical octet pole at C103 when we enlarge the search on the physical sheet. Its energy is $z-\Tth=(194.6-107.6i)\MeV$, where $\Tth=m_\pi+M_\Sigma$. The pole is sensitive to the spacing correction in Eq.~(\ref{eq:spacing}). Reducing that term to $88.8\%$ of its fitted value moves the pole through the high-energy edge of the window.

We therefore bound the singlet interaction and the larger octet eigenvalue at C103 at its actual lattice spacing [Eq.~(\ref{eq:extraC})]. We call the refit $\Oc$. A direct contour count in the enlarged window gives zero nonreal poles for both signs.

For $\Oc$ and for both signs constructed from it we obtain
\begin{align}
 \chi^2_{14}&=16.11,\quad \chi^2_{15}=17.89,\nonumber\\
 \chi^2_{20}&=18.94,\quad \chi^2_{\rm P}=0.59 .
 \label{eq:fitcost}
\end{align}
\begin{table}[t]
\caption{Resonance mass and half-width on D200 in MeV. The groups vary the pole constraint, the levels fitted and the intermediate states. The middle pair uses a weaker continuum restriction. All entries are refits. As in BaSc \cite{Bb}, the sheet signs are $(-,+)$ for $\ps$ and $\kb$. Above the $\kb$ threshold this sheet is no longer adjacent to the real axis across both open channels.}
\label{tab:width}
\begin{ruledtabular}
\setlength{\tabcolsep}{3pt}
\begin{tabular}{lrrrr}
Fit & $\chi^2_{14}$&$\chi^2_{20}$&$\re z$&$-\im z$\\\hline
Released, local &14.85&17.71&1473.9&33.2\\
Released, spurious pole &12.90&14.34&1466.7&25.4\\
O &15.90&18.84&1481.1&36.5\\
$\Oc$ &16.11&18.94&1481.7&37.0\\\hline
15 levels &14.50& --- &1479.4&32.9\\
20 levels &15.21&17.60&1478.2&33.7\\\hline
O without $\pi\pi\Lambda$ &15.99&18.84&1481.2&36.6\\
O without octet vertices &15.80&18.76&1480.8&36.5
\end{tabular}
\end{ruledtabular}
\end{table}

The largest marginal residual in the twenty levels is $2.10$ standard deviations for the lowest rest level. The fit has 50 variables, including six pole coordinates, with 12 equality constraints, active bounds and quadratic penalties. A simple parameter count would be misleading. In 64 conditional refits of $\Oc$, 10 reached or exceeded the observed $\chi^2_{20}$ with the mass target and level selection held fixed (Appendix~\ref{app:fit}).

\subsection{The width of the D200 resonance}
For $\Oc$ the resonance is at $(1481.7-37.0i)\MeV$. BaSc obtained $[1455(13)(2)(17)-i\,11.5(4.4)(4)(0.1)]\MeV$ \cite{Bb}. The real parts differ by $27\MeV$, and the width $\Gamma=-2\im z$ is larger by a factor of 3.2. The poles are on opposite sides of the $\kb$ threshold at $1466.1\MeV$ in real part. Above this threshold the sheet we follow is no longer the sheet adjacent to the physical axis across both open channels. We compare the two continuations without treating the BaSc resonance as an independent measurement.

How much of this width comes from imposing a double pole? Table~\ref{tab:width} compares three variations.

\paragraph{Double-pole constraint.}
Our reference is a local fit with the double-pole equations removed. Each of the 38 common short-range parameters can move from O by up to $40\%$ of its individual bound. This fit gives $\chi^2_{14}=14.85$, passes the original physical-sheet check at 64 mass inputs and returns both poles to themselves on the closed path below. Imposing the double pole in O raises the cost by 1.05 and adds $6.6\MeV$ to a width already near $66\MeV$. A less restricted search lowers the cost further at the expense of a spurious singlet pole at $(2399-128i)\MeV$ on C103. Neither comparison distinguishes the two signs, whose residuals are identical.

\paragraph{Five additional levels.}
The middle two rows use the same continuum restriction at $200\MeV$ above threshold, the same virtual pole and the same $P$ waves. Including the five levels lowers the mass by $1.2\MeV$ and increases the half-width by $0.8\MeV$. At all six matched target masses the absolute changes stay below $1.3$ and $1.4\MeV$, respectively. The fifteen-level fits already produce large widths.

\paragraph{Crossed baryons.}
Omitting the exchange and self-energy together for $\pi\pi\Lambda$, or removing all octet vertices, changes the fitted half-width by at most $0.1\MeV$. Deleting exchange alone at fixed contact couplings moves the fourteen levels by at most $0.11\MeV$, although this last variation breaks the relation between the two spectator choices. No single change accounts for the remaining width.

Figure~\ref{fig:scan}(b) shows the cost of moving the resonance toward the BaSc central value with the C103 conditions in place. At $(1465.4-21.5i)\MeV$ the cost rises to $\chi^2_{14}=24.63$, and only \emph{Loop} still gives exchange on the closed path. At the BaSc central value $\chi^2_{14}$ reaches 53.65 and a physical-sheet pole appears at the physical masses. These local fits disfavor a narrow resonance within the parametrization explored here.

\subsection{Three further levels in the moving frame}
For the three additional $G(2)$ energies near $1539\MeV$ \cite{Skinner}, pairing levels and calculated roots in energy order gives $\chi^2_{23}=451.02$ in $\Oc$. In particular the fourth root, at $1527.71\MeV$, lies $11.15\MeV$ below the measured level, a discrepancy of 19.4 marginal errors in the energy shift. Including mass fluctuations in the residual covariance still gives $\chi^2_{23}=157.04$.

Fitting all 23 levels in O moves the fourth root to $1537.92\MeV$ but raises $\chi^2_{14}$ to 38.50. Even releasing the virtual state and the double pole leaves it at 36.63. The three energies change order in 571 of 800 samples. Without operator overlaps in this comparison we cannot identify their partners among the nearby roots from energy ordering alone. The discrepancy for the ordered pairing remains unresolved.

\subsection{Can the two poles coincide on D200?}
\label{sec:one}
Exchange along a path near D200 leaves open whether the two poles could coincide at D200 itself. Releasing the virtual-state constraint and imposing the double zero there gives a local fit at $z_*=(1411.3-68.1i)\MeV$. The four selected levels near the $\kb$ threshold used in Appendix~\ref{app:four} give $\chi^2_4=3.29$, while the fourteen give $\chi^2_{14}=30.78$. Appendix~\ref{app:four} explains why a stronger exclusion based on the four levels depends on the assumed left-hand cut.

\section{Following the two poles}
\subsection{Exchange on a closed path}
For $\Oc$ the poles at the physical masses are
\begin{align}
 z_b&=(1392.2-109.2i)\MeV,\nonumber\\
 z_n&=(1424.8-28.7i)\MeV.
\end{align}
The subscripts refer to the broad and narrow poles at the start. We keep those labels throughout the continuation. Sorting by mass or width at each step can change the labels even if neither trajectory ends on the other pole.

A direct test uses the squared separation
\begin{equation}
 \Delta=(z_b-z_n)^2,\qquad
 \nu=\frac{1}{2\pi}\oint\dd\arg\Delta.
 \label{eq:winding}
\end{equation}
If the same two poles return as a pair, $\Delta$ returns to its initial value. One turn of its phase changes the sign of $\sqrt{\Delta}=z_b-z_n$, so the poles have exchanged. More generally, an odd $\nu$ gives exchange. This test requires two simple, separated poles on the path and a common energy sheet.

The reason for using two mass variables is apparent near a double zero. Expand Eq.~(\ref{eq:pole}) about $(z_*,\bu_*)$. The term linear in $z-z_*$ vanishes. To leading order,
\begin{equation}
 (z-z_*)^2 \simeq
 -2\,\frac{\Dpole_{m_\pi}\,\Delta m_\pi+
              \Dpole_{m_K}\,\Delta m_K}{\Dpole_{zz}},
 \label{eq:sqrt}
\end{equation}
where the derivatives are evaluated at the double zero. If the two complex coefficients have different phases modulo $\pi$, a small mass loop around $\bu_*$ takes the right-hand side once around zero.

For the pair in Eq.~(\ref{eq:pair}) we use
\begin{equation}
 \bv=(-0.46924,\,0.24525,\,0.52406,\,-0.13254)^T .
 \label{eq:vec}
\end{equation}
We measure all four couplings in units of $1/\Lchi$ and bound the magnitudes of the dimensionless coefficients by one. The length $\|\bv\|=0.757$ is a choice in this basis. Its direction makes the shift orthogonal to the common coefficients in the quadratic penalty, so the fit gives neither sign a preference (Appendix~\ref{app:fit}).

Table~\ref{tab:exchange} gives the resulting double poles. The two points of coalescence differ by about $2.4\MeV$ on \emph{Loop} and $2.5\MeV$ on \emph{Poly}. To pass between the two points, we follow the straight segment from $\bu_{\rm P}$ to the first vertex below, traverse the polygon in the indicated order, then retrace the segment. In MeV the vertices are
\begin{align}
 &(182.8,485.30),\quad (192.4,484.50),\nonumber\\
 &(192.4,486.25),\quad (182.8,487.05).
 \label{eq:poly}
\end{align}
The result is the same for both mass interpolations. With the minus sign the two poles exchange. With the plus sign they return individually. Reversing the direction gives $\nu=-1$ and 0, respectively. The smallest sampled separation is $6.35\MeV$ or greater.

\begin{table}[!tbp]
\caption{Coalescences for the two signs of $\Oc$. Masses, energies and path heights are in MeV. The winding $\nu$ refers to Eq.~(\ref{eq:poly}). The last column gives the height at which the open path of Eq.~(\ref{eq:path}) hits the coalescence.}
\label{tab:exchange}
\begin{ruledtabular}
\setlength{\tabcolsep}{3pt}
\begin{tabular}{lcrrcrr}
Map & Sign & $m_{\pi*}$ & $m_{K*}$ & $z_*$ & $\nu$ & $h_*$\\\hline
\emph{Loop} & $-$ & 189.20 & 485.63 & $1413.5-54.4i$ &1&6.75\\
\emph{Loop} & $+$ & 191.08 & 484.12 & $1412.2-53.5i$ &0&4.94\\
\emph{Poly} & $-$ & 184.66 & 486.10 & $1410.4-55.2i$ &1&5.87\\
\emph{Poly} & $+$ & 186.67 & 484.59 & $1409.1-54.4i$ &0&3.99
\end{tabular}
\end{ruledtabular}
\end{table}

\subsection{The singlet and octet at equal masses}
We now follow a single path directly from the physical point to $\bu_{\rm S}$, without first going around the polygon,
\begin{equation}
 \bu(t)=(1-t)\bu_{\rm P}+t\bu_{\rm S}
             +\big(0,4h\,t(1-t)\big).
 \label{eq:path}
\end{equation}
The parameter $t$ runs from zero to one. The height $h$ is the change in kaon mass at the midpoint relative to a straight line.

On the way to symmetry each pole meets its complex conjugate below threshold and splits into two real virtual poles. There is a choice at this collision. We follow the shallower virtual pole for both signs. Equivalently, in the variable $\kappa=-i q_{\ps}$ we take the larger real $\kappa$ just after the collision. This pole passes through $\kappa=0$ and becomes bound. The closed-path test above precedes these collisions.

\begin{figure*}[t]
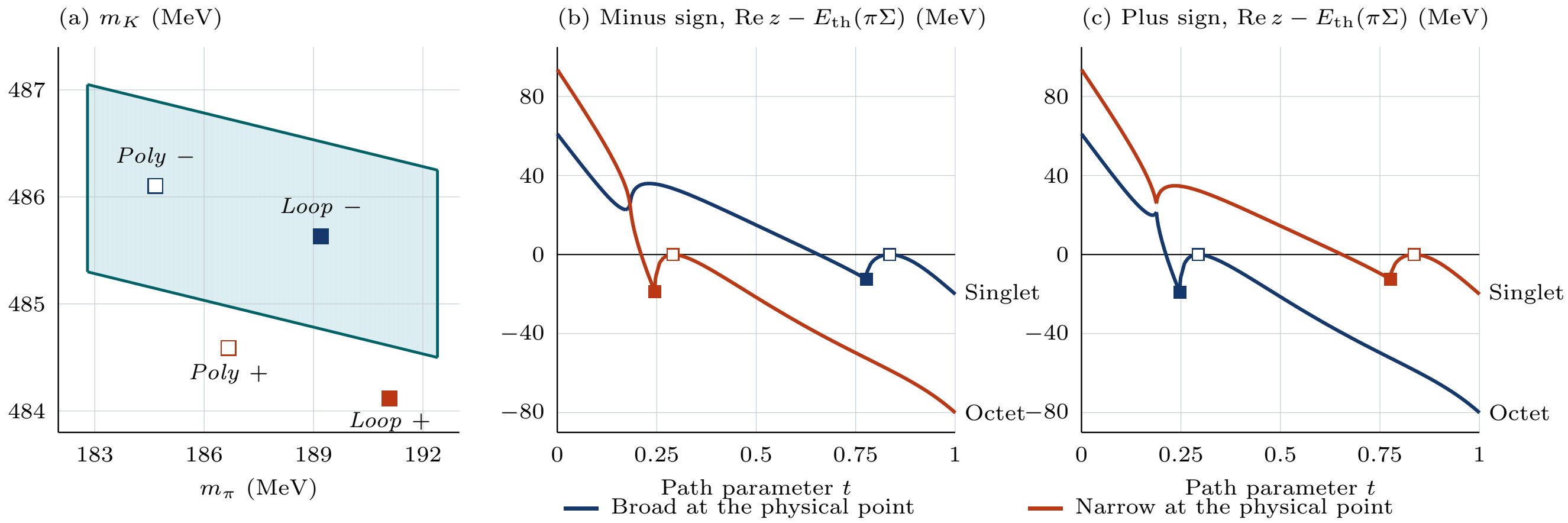

\centering
\resizebox{0.995\textwidth}{!}{%
\setlength{\unitlength}{1pt}
%
}
\caption{(a) The same mass loop encloses both minus points and leaves both plus points outside. Filled and open squares denote \emph{Loop} and \emph{Poly}. (b),(c) Real part of the pole energy relative to the moving $\ps$ threshold in MeV along the open path at $h=5.35\MeV$ on \emph{Loop}. Blue and orange curves follow the broad and narrow poles from the physical point. Filled squares mark collisions with conjugate poles. Open squares mark passage through threshold. The endpoint energies agree, while the poles reaching them are interchanged.}
\label{fig:paths}
\end{figure*}

At $h=5.35\MeV$ the initially broad pole reaches the singlet for the minus sign and an octet for the plus sign (Fig.~\ref{fig:paths}). The narrower pole takes the other assignment. On \emph{Loop} the final energies are $1608.0\MeV$ for the singlet and $1548.0\MeV$ for the octet. On \emph{Poly} they are $1607.4$ and $1547.3\MeV$. The \emph{Loop} binding energies reach the imposed limits of $20$ and $80\MeV$. The endpoint energies are therefore constrained inputs to the interpretation. The continuation determines which pole reaches each multiplet.

The product $8\otimes8$ contains two copies of the octet. At equal masses an invariant interaction can mix the two copies \cite{Jido,BC}. We therefore project the pole vector onto the singlet and onto the full two-dimensional octet space in the $I=0$ sector. The octet reached at $\bu_{\rm S}$ is the more deeply bound of the two states followed here. Either choice of octet basis gives the same total projection. Connecting this pole to a particular C103 level would require continuing to that heavier mass.

\subsection{Sensitivity to the chosen path and mass point}
We can vary the path at fixed interaction, or move the target mass used to fit the interaction. The first variation determines how accurately the path must be specified. The second tests whether comparable fits occur elsewhere.

For the open path, inserting $t_*=(m_{\pi*}-m_{\pi{\rm P}})/(m_{\pi{\rm S}}-m_{\pi{\rm P}})$ in Eq.~(\ref{eq:path}) fixes each critical height. The interval between the two critical heights on both interpolations is $4.94<h/\mathrm{MeV}<5.87$. For the polygon, translating all four vertices vertically by $\epsilon$ keeps the two minus points inside and the two plus points below for
\begin{equation}
 -0.389<\epsilon/\mathrm{MeV}<0.866 .
 \label{eq:translate}
\end{equation}
The height above the lower edge is $m_K-485.30+(m_\pi-182.8)/12$ in MeV and the polygon is $1.75\MeV$ tall. Its minimum distance from the boundary of the common single-hadron data region is $4.06\MeV$. The smaller tolerance in Eq.~(\ref{eq:translate}) concerns the location of the double poles. For comparison, the D200 errors on $am_\pi$ and $am_K$ correspond to $0.78$ and $0.50\MeV$ at fixed spacing \cite{Bb}. The uncertainty in the common scale adds several MeV to absolute masses and is correlated between them. Tracing this narrow polygon directly with present ensembles would be impractical.

\begin{figure*}[t]
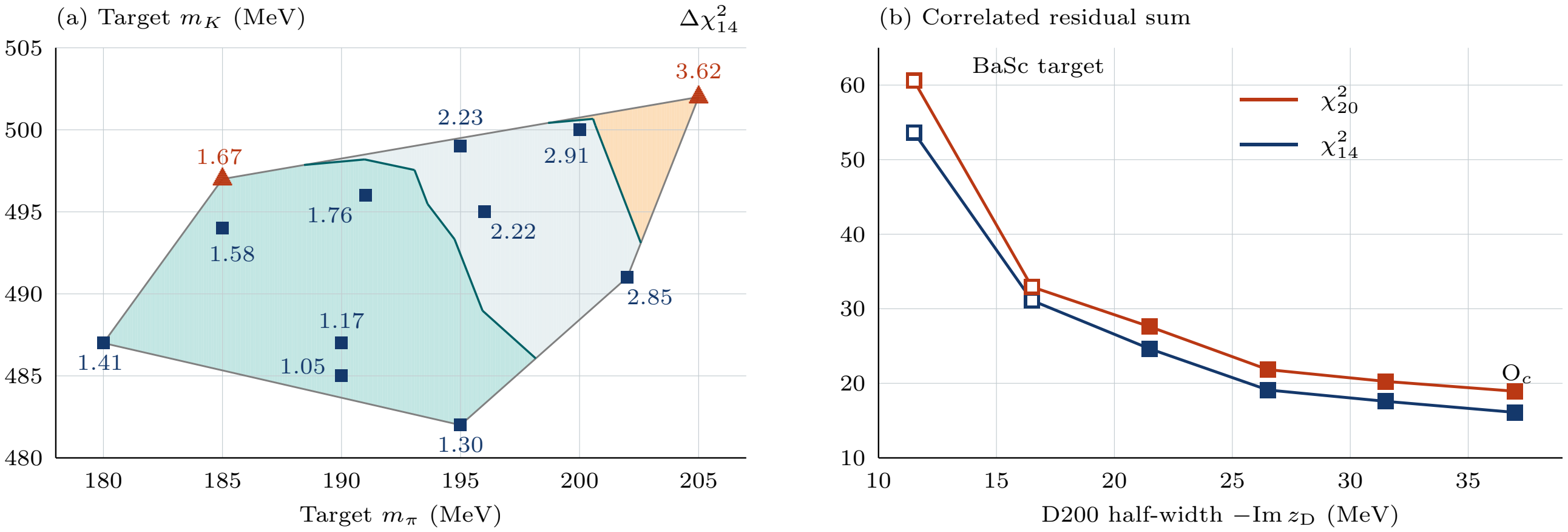

\centering
\resizebox{0.985\textwidth}{!}{%
\setlength{\unitlength}{1pt}
}}}%
\put(223.241,145.76){\makebox(0,0){\color{rust}$3.62$}}%
\put(156.828,102.2){{\color{navy}\makebox(0,0){\rule[-1.9pt]{3.8pt}{3.8pt}}}}%
\put(165.828,96.2){\makebox(0,0){\color{navy}$2.22$}}%
\put(201.103,81.88){{\color{navy}\makebox(0,0){\rule[-1.9pt]{3.8pt}{3.8pt}}}}%
\put(208.103,75.88){\makebox(0,0){\color{navy}$2.85$}}%
\put(119.931,107.28){{\color{navy}\makebox(0,0){\rule[-1.9pt]{3.8pt}{3.8pt}}}}%
\put(108.931,101.18){\makebox(0,0){\color{navy}$1.76$}}%
\put(75.655,97.12){{\color{navy}\makebox(0,0){\rule[-1.9pt]{3.8pt}{3.8pt}}}}%
\put(78.655,89.12){\makebox(0,0){\color{navy}$1.58$}}%
\put(186.345,127.6){{\color{navy}\makebox(0,0){\rule[-1.9pt]{3.8pt}{3.8pt}}}}%
\put(182.345,119.6){\makebox(0,0){\color{navy}$2.91$}}%
\put(112.552,61.56){{\color{navy}\makebox(0,0){\rule[-1.9pt]{3.8pt}{3.8pt}}}}%
\put(112.552,68.56){\makebox(0,0){\color{navy}$1.17$}}%
{\color{gridgray}%
\put(278.89,26){\rule{0.22pt}{127pt}}%
}%
\put(279,19){\makebox(0,0){$10$}}%
{\color{gridgray}%
\put(315.44,26){\rule{0.22pt}{127pt}}%
}%
\put(315.55,19){\makebox(0,0){$15$}}%
{\color{gridgray}%
\put(351.99,26){\rule{0.22pt}{127pt}}%
}%
\put(352.1,19){\makebox(0,0){$20$}}%
{\color{gridgray}%
\put(388.55,26){\rule{0.22pt}{127pt}}%
}%
\put(388.66,19){\makebox(0,0){$25$}}%
{\color{gridgray}%
\put(425.1,26){\rule{0.22pt}{127pt}}%
}%
\put(425.21,19){\makebox(0,0){$30$}}%
{\color{gridgray}%
\put(461.65,26){\rule{0.22pt}{127pt}}%
}%
\put(461.76,19){\makebox(0,0){$35$}}%
{\color{gridgray}%
\put(279,25.89){\rule{212pt}{0.22pt}}%
}%
\put(275,26){\makebox(0,0)[r]{$10$}}%
{\color{gridgray}%
\put(279,48.98){\rule{212pt}{0.22pt}}%
}%
\put(275,49.09){\makebox(0,0)[r]{$20$}}%
{\color{gridgray}%
\put(279,72.07){\rule{212pt}{0.22pt}}%
}%
\put(275,72.18){\makebox(0,0)[r]{$30$}}%
{\color{gridgray}%
\put(279,95.16){\rule{212pt}{0.22pt}}%
}%
\put(275,95.27){\makebox(0,0)[r]{$40$}}%
{\color{gridgray}%
\put(279,118.25){\rule{212pt}{0.22pt}}%
}%
\put(275,118.36){\makebox(0,0)[r]{$50$}}%
{\color{gridgray}%
\put(279,141.34){\rule{212pt}{0.22pt}}%
}%
\put(275,141.45){\makebox(0,0)[r]{$60$}}%
{\color{black}%
\put(278.775,26){\rule{0.45pt}{127pt}}%
\put(279,25.775){\rule{212pt}{0.45pt}}%
}%
\put(279,162){\makebox(0,0)[l]{(b) Correlated residual sum}}%
\put(385,8){\makebox(0,0){D200 half-width $-\mathrm{Im}\,z_{\rm D}$ (MeV)}}%
{\color{navy}%
\put(436.202,43.51){\rotatebox{-4.881}{\rule[-0.45pt]{40.155pt}{0.9pt}}}%
\put(399.627,47.03){\rotatebox{-5.498}{\rule[-0.45pt]{36.819pt}{0.9pt}}}%
\put(362.952,59.77){\rotatebox{-19.207}{\rule[-0.45pt]{38.806pt}{0.9pt}}}%
\put(326.359,74.76){\rotatebox{-22.289}{\rule[-0.45pt]{39.603pt}{0.9pt}}}%
\put(289.592,126.79){\rotatebox{-54.898}{\rule[-0.45pt]{63.676pt}{0.9pt}}}%
}%
\put(476.17,40.1){{\color{navy}\makebox(0,0){\rule[-2.5pt]{5pt}{5pt}}}}%
\put(436.24,43.51){{\color{navy}\makebox(0,0){\rule[-2.5pt]{5pt}{5pt}}}}%
\put(399.67,47.03){{\color{navy}\makebox(0,0){\rule[-2.5pt]{5pt}{5pt}}}}%
\put(363.1,59.77){{\color{navy}\makebox(0,0){\rule[-2.5pt]{5pt}{5pt}}}}%
\put(326.53,74.76){{\color{navy}\makebox(0,0){\rule[-2.5pt]{5pt}{5pt}}}}%
\put(326.53,74.76){{\color{white}\makebox(0,0){\rule[-1.5pt]{3pt}{3pt}}}}%
\put(289.96,126.79){{\color{navy}\makebox(0,0){\rule[-2.5pt]{5pt}{5pt}}}}%
\put(289.96,126.79){{\color{white}\makebox(0,0){\rule[-1.5pt]{3pt}{3pt}}}}%
{\color{rust}%
\put(436.206,49.68){\rotatebox{-4.339}{\rule[-0.45pt]{40.125pt}{0.9pt}}}%
\put(399.625,53.34){\rotatebox{-5.715}{\rule[-0.45pt]{36.833pt}{0.9pt}}}%
\put(362.946,66.62){\rotatebox{-19.958}{\rule[-0.45pt]{38.987pt}{0.9pt}}}%
\put(326.386,78.96){\rotatebox{-18.646}{\rule[-0.45pt]{38.676pt}{0.9pt}}}%
\put(289.569,142.82){\rotatebox{-60.202}{\rule[-0.45pt]{73.67pt}{0.9pt}}}%
}%
\put(476.17,46.65){{\color{rust}\makebox(0,0){\rule[-2.5pt]{5pt}{5pt}}}}%
\put(436.24,49.68){{\color{rust}\makebox(0,0){\rule[-2.5pt]{5pt}{5pt}}}}%
\put(399.67,53.34){{\color{rust}\makebox(0,0){\rule[-2.5pt]{5pt}{5pt}}}}%
\put(363.1,66.62){{\color{rust}\makebox(0,0){\rule[-2.5pt]{5pt}{5pt}}}}%
\put(326.53,78.96){{\color{rust}\makebox(0,0){\rule[-2.5pt]{5pt}{5pt}}}}%
\put(326.53,78.96){{\color{white}\makebox(0,0){\rule[-1.5pt]{3pt}{3pt}}}}%
\put(289.96,142.82){{\color{rust}\makebox(0,0){\rule[-2.5pt]{5pt}{5pt}}}}%
\put(289.96,142.82){{\color{white}\makebox(0,0){\rule[-1.5pt]{3pt}{3pt}}}}%
{\color{rust}%
\put(391,136.45){\rule{18pt}{1.1pt}}%
}%
\put(416,137){\makebox(0,0)[l]{$\chi^2_{20}$}}%
{\color{navy}%
\put(391,122.45){\rule{18pt}{1.1pt}}%
}%
\put(416,123){\makebox(0,0)[l]{$\chi^2_{14}$}}%
\put(477,52){\makebox(0,0){$\mathrm{O}_c$}}%
\put(308,147){\makebox(0,0)[l]{BaSc target}}%
\end{picture}%
}
\caption{(a) Increase in $\chi^2_{14}$ above the local released fit (14.85) when a double pole is imposed at the indicated masses. The contours at 2 and 3 separate the three shaded bands. The entire interpolated region is below 4. Triangles mark the two fits that also satisfy Eq.~(\ref{eq:extraC}) before refitting. The shading concerns fit quality alone. (b) Cost of moving the D200 pole toward the BaSc result at fixed target mass with the C103 conditions imposed. Both parts of the pole energy vary. The rightmost points show $\Oc$ with the resonance free. Open squares indicate a spurious pole at the physical masses.}
\label{fig:scan}
\end{figure*}

Figure~\ref{fig:scan}(a) compares twelve twenty-level fits with the virtual pole fixed and the D200 resonance free, using the continuum restrictions of O. We subtract the local released value 14.85 throughout. The resulting $\Delta\chi^2_{14}$ ranges from 1.05 to 3.62, so all twelve targets and every point of the linear interpolation lie below four. This comparison precedes the C103 test. Only two of the twelve stored solutions satisfy both extra inequalities in Eq.~(\ref{eq:extraC}) without a refit, at $(185,497)$ and $(205,502)\MeV$.

\paragraph{A second path to symmetry.}
Of these two targets, $(205,502)\MeV$ admits a common range of path heights for both interpolations. There the two signs give $\chi^2_{14}=18.47$ and $\chi^2_{20}=20.91$. At $h=34.5\MeV$ the broader pole reaches an octet for the minus sign and the singlet for the plus sign on both maps. A separate closed path exchanges the poles only for the minus sign. Appendix~\ref{app:second} gives the two paths and the checks for unwanted poles. Thus a second fitted interaction exhibits the ambiguity, although the path that reveals it depends on the fit.

\subsection{Independent three-particle interactions}
The octet vertices already generate a $\pi\pi\Lambda$ cut. To vary its strength independently, we add a transition from $\ps$ and a direct $\pi\pi\Lambda$ interaction. We take $(t_3,w_3)=(-0.75,0.25)$ as trial strengths below unity in the convention $\Omega_3=-1$ at the D200 three-particle threshold (Appendix~\ref{app:dynbox}). This normalization sets the scale of the variation without matching either coupling to the $\Sigma(1385)$ width. The refit gives $\chi^2_{14}=18.03$ and $z_{\rm D}=(1486.1-37.1i)\MeV$.

On \emph{Loop} the two assignments at $h=5.35\MeV$ persist. On \emph{Poly} the coalescences move to $(182.21,488.55)$ and $(183.97,487.68)\MeV$, both outside the polygon. The broad pole now reaches the singlet for either sign at the original height. The critical heights become $8.46$ and $9.47\MeV$, so a path at $h=9.00\MeV$ separates the assignments again.

\section{Lattice input away from the two lines}
\label{sec:forecast}
The sensitivity of the poles near coalescence has little effect on the real energy levels in this example. The complex pole separation varies as a square root, whereas an isolated real root of the box equation moves smoothly. At the central target in a $5$ fm box, changing the sign moves the ground level by less than $0.05\MeV$.

An ensemble away from both lines can have much greater sensitivity. At fixed $\delta$, the derivative of $\Lchi(\bd_+-\bd_-)$ with respect to $\tau$ on the physical--D200 line is $4\delta^2\bv/3$, while at symmetry even the first transverse derivative vanishes. This favors unequal quark masses and a change in the trace. The difference in the couplings grows by nearly a factor of ten between the first and last mass pairs in Table~\ref{tab:proposal}.

\begin{table}[!tbp]
\caption{Ground-level shifts $\Delta E^\pm=E_0^\pm-\Tth$ from the threshold on each ensemble, for the two signs of $\Oc$. Masses and shifts are in MeV and $L$ is in fm. Bars show the absolute difference on a common scale, using unrounded energies. Near the double pole the level barely moves.}
\label{tab:proposal}
\begin{ruledtabular}
\setlength{\tabcolsep}{3.3pt}
\begin{tabular}{rrclrrr@{\hspace{4pt}}l}
$m_\pi$ & $m_K$ & $L$ & Map & $\Delta E^-$ & $\Delta E^+$ & Gap &\\\hline
190&485&5&\emph{Loop}&$-10.62$&$-10.58$&0.043&\gapbar{0.65}\\
   &   & &\emph{Poly}&$-10.91$&$-10.86$&0.045&\gapbar{0.68}\\
220&505&4.5&\emph{Loop}&$-16.36$&$-16.94$&0.58&\gapbar{8.70}\\
   &   & &\emph{Poly}&$-17.13$&$-17.75$&0.62&\gapbar{9.30}\\
270&515&6&\emph{Loop}&$-22.14$&$-24.73$&2.59&\gapbar{38.85}\\
   &   & &\emph{Poly}&$-23.74$&$-26.41$&2.67&\gapbar{40.05}
\end{tabular}
\end{ruledtabular}
\end{table}

A contact-model scan of 1733 mass and volume combinations suggested $(270,515)\MeV$ at $L=6$ fm. Of these combinations, 1331 passed cuts on thresholds, the sign of the level derivative and single-hadron coverage. At the selected point the calculation with crossed exchange gives gaps of $2.59$ and $2.67\MeV$. Raising the momentum cutoff changes the shifts by less than $0.001\MeV$. Adding the independent three-particle interactions increases the gaps to $3.64$ and $3.81\MeV$. The contact model even reverses the ordering for the same two flavor assignments.

For the two fixed predictions, an error below $0.86\MeV$ on the shift puts the smaller gap above three times the measurement error. How much separation survives a new fit is a different question. In a contact refit with opposite assignments, four energies at the same masses and $L=4$ and $5.5$ fm differed by at most $0.15\MeV$, while the ground level at $(235,510)\MeV$ in a $3.5$ fm box moved by about $0.66\MeV$. A joint fit should therefore include several levels at different masses and volumes and retain their correlations with the single-hadron energies.

\section{Conclusions}
The two quark-mass lines leave the singlet assignment of the $\Lambda(1405)$ poles undetermined. In our central example, changing the derivative couplings by $0.16\%$ at the target moves the double pole far enough to reverse the assignment along a fixed path. The amplitudes on the lines remain identical. We find the same ambiguity at a second target with a different path.

The equality on the lines is independent of the D200 width, but both numerical examples lie on a broad-resonance branch. A width near $66\MeV$ persists in the local fit with the double-pole condition removed. Whether an interaction reproducing the narrower BaSc resonance can also reverse the assignment remains open. A narrow pole confirmed at additional volumes would challenge the short-range interactions used here. The three extra $G(2)$ energies also remain unexplained when paired by order.

The path itself is sensitive to three-particle dynamics. On \emph{Poly} the added $\pi\pi\Lambda$ interactions move a path separating the assignments from $h=5.35$ to $9.00\MeV$. The small tolerance near coalescence favors measuring levels farther away, where the real spectrum is more sensitive to the couplings. The scan suggests adding $(270,515)\MeV$ at $L=6$ fm to a joint fit. The two central predictions there differ by about $2.6\MeV$, with both the size and the sign of the shift dependent on the interaction.

\begin{acknowledgments}
The authors thank the BaSc Collaboration for making the spectrum samples publicly available.
\end{acknowledgments}
\section*{Conflict of interest}
The authors declare that they have no conflicts of interest.

\section*{Use of AI tools}
The authors used Claude Opus 5.5 (Anthropic) to draft the Introduction (Sec.~\ref{sec:introduction}), translate the manuscript, revise the wording and correct the grammar. They also used it to identify and resolve cases in which the same symbol denoted different quantities. The authors take responsibility for the content of this article.

\section*{Data availability}
The data supporting the findings of this study are available from the authors upon reasonable request.

\appendix
\section{Single-hadron fits}\label{app:mass}
\subsection{Quark and meson masses}
We match the physical point and C103 in both continuum interpolations. At D200 the spectrum uses the lattice inputs in Table~\ref{tab:mass}, while the paths use the continuum fits. We identify the $\eta$ coupling with $f_8=[(f_\eta^8)^2+(f_{\eta'}^8)^2]^{1/2}$ \cite{eta}. Absolute decay constants matter because each contact vertex contains $1/(f_i f_j)$ \cite{KSflow,Conigli,BMWratio}.
To convert on-shell masses to quark mass coordinates we invert the pion and kaon relations used in Ref.~\cite{Guo}. Put $a_l=2B_0m_l$, $a_s=2B_0m_s$, $y=(a_l+a_s)/2$, $b=(a_l+2a_s)/3$. For $\ell(x)=x\log(x/\mu^2)/(32\pi^2 f_0^2)$ define
\begin{align}
 A(x)&=\frac{8}{f_0^2}\left[(2y+a_l)(2L_6-L_4)+x(2L_8-L_5)\right],\nonumber\\
 m_\pi^2&=a_l[1+\ell(a_l)-\ell(b)/3+A(a_l)],\nonumber\\
 m_K^2&=y[1+2\ell(b)/3+A(y)] .
\end{align}
The scale is $\mu=770\MeV$ and $f_0=79.3\MeV$. In units of $10^{-3}$ we set $L_4=-0.06$, $L_5=1.34$, $L_6=0.15$ and $L_8=0.94$. We use these coordinates for both interpolations. We define $\bu_{\rm S}$ as the lighter symmetric root of the quadratic in $(1,\tau,\tau^2,I_2)$ that vanishes at the three input masses. A change of mass coordinates generally changes the second line used in the construction.

The octet data of Ref.~\cite{RQ} enter for $m_\pi<450\MeV$, $L\ge2.3$ fm and $m_\pi L\ge4$, with one mass per symmetric ensemble. We use the CLS $f_\pi$ values of Ref.~\cite{KSflow} divided by $\sqrt2$, Wilson ratios from Ref.~\cite{Conigli} and BMW ratios from Ref.~\cite{BMWratio} for $m_\pi<450\MeV$, $m_K<610\MeV$ and $m_\pi L\ge3.5$. Unity ratios at symmetry carry no weight. For the $\eta$ sector \cite{eta} we retain nonsymmetric masses and all available octet decay constants. The CLS inverse spacings follow Ref.~\cite{RQ}. At D200 we use $a=0.0633$ fm for the dimensionful inputs including $m_\eta,f_\pi,f_8$. At C103 we divide the pseudoscalar decay constant of Ref.~\cite{Su} by $\sqrt2$.

\begin{table}[!tbp]
\caption{Single-hadron inputs in MeV. The last two columns give the continuum functions at the D200 meson masses. C103 provides a common matching condition \cite{Su}.}
\label{tab:mass}
\begin{ruledtabular}
\setlength{\tabcolsep}{3pt}
\begin{tabular}{lrrrrr}
 & Phys. & D200 & C103 & \emph{Loop} & \emph{Poly}\\\hline
$m_\pi$ &138.04&203.64&713.42&203.64&203.64\\
$m_K$ &495.65&486.38&713.42&486.38&486.38\\
$m_\eta$ &547.85&551.14&713.42&534.73&534.79\\
$M_N$ &938.92&979.75&1613.8&990.57&986.41\\
$M_\Sigma$ &1193.15&1194.04&1613.8&1204.04&1201.98\\
$M_\Lambda$ &1115.68&1132.90&1613.8&1137.19&1134.78\\
$M_\Xi$ &1318.29&1295.03&1613.8&1307.67&1307.19\\
$f_\pi$ &92.40&93.40&143.05&96.11&95.50\\
$f_K$ &110.00&107.88&143.05&110.74&110.59\\
$f_8$ &118.80&113.57&143.05&117.70&117.79
\end{tabular}
\end{ruledtabular}
\end{table}

\subsection{Interpolation and weights}
All masses in the following formulas are in GeV. Define
\begin{align}
 t&=(m_\pi^2+2m_K^2)/3,\quad x=(t-0.17)/0.10,\nonumber\\
 y&=(m_K^2-m_\pi^2)/0.20,\qquad e=(4m_K^2-m_\pi^2)/3 .
\end{align}
With $\mathrm{Id}_n$ the identity, and following flavor expansions about the symmetric line \cite{Flav,FlavF}, we use the columns for the decay constants in the order $\pi,K,8$
\begin{equation}
 {\bf 1},\ x{\bf 1},\ x^2{\bf 1},\ yv,\ xyv,\ y^2\mathrm{Id}_3,\qquad
 v=(-2,1,2)^T/3 .
\end{equation}
For \emph{Loop} the three extra terms are $-2a-b$ for the pion, $-3(a+2b+c)/4$ for the kaon and $-3b$ for the octet current. Here $a$, $b$ and $c$ are the values of $w\log(w/0.77^2)/(32\pi^2\,0.0877)$ at $m_\pi^2$, $m_K^2$ and $e$, respectively. For $a'=a_{\rm lat}/(0.08\ {\rm fm})$, the $f_\pi$ row has extra columns $a'^2(1,x,y)$ and $f_8$ has $a'(1,y)$. The ratio uses the continuum denominator and adds $ya'^2$ to the numerator design with separate CLS and BMW coefficients. BMW has one more column $y\exp(4-m_\pi L)(4/(m_\pi L))^{3/2}$. We fit the ratio directly.

We fit the octet masses themselves \cite{RQ}. This absorbs into the single-hadron input any contributions from internal three-quark forces, such as those studied in Ref.~\cite{Noh} and discussed at Baryons 2025 \cite{Proc}. For baryons in the order $N,\Sigma,\Lambda,\Xi$, define $d=(-1,2,-2,-1)^T$ and $f=(1,0,0,-1)^T$. Use the columns
\begin{equation}
 {\bf 1},\ x{\bf 1},\ x^2{\bf 1},\ yd,\ yf,\ xyd,\ xyf,\ y^2\mathrm{Id}_4
\end{equation}
and $a'^2({\bf 1},x{\bf 1},yd,yf)$. For \emph{Loop} the additional loop vector is the axial matrix of Eq.~(5.15) of Ref.~\cite{RQ} at $D_A=0.8,F_A=0.46$ times the three functions
\begin{equation}
 -\frac{2m^3}{(4\pi\,0.10)^2}
 \left[\sqrt{1-r^2/4}\arccos(r/2)+\frac{r}{2}\log r\right],
\end{equation}
where $m=m_\pi,m_K,\sqrt e$ and $r=m/0.82$. \emph{Poly} omits both loop vectors. For $m_\eta^2$ the offset is $e$ and the basis is $z_\eta(1,x,a'^2)$, with $z_\eta=y^2$ for \emph{Poly}. For \emph{Loop} multiply $y^2$ by
\begin{equation}
 \frac{2(0.76)^2}{b_\eta+\sqrt{b_\eta^2+32(0.20 y)^2/9}},
 \qquad b_\eta=0.76^2-2(0.20 y)/3 .
\end{equation}
This functional form allows for repulsion from a heavier singlet.

We add error floors of $0.5,2,5,6\MeV$ in quadrature to those of $f_\pi,f_8$, the baryons and $m_\eta$, and $0.004$ to the ratio. For the squared mass the error is propagated linearly. To specify the regularization, a coefficient $c$ of width $w$ adds $(c/w)^2$. A dash denotes an unpenalized coefficient. In column order the widths in units of $10^{-3}\GeV$ for the decay constants are
\begin{gather}
 (-,-,1.5,-,4,5,5,5,4,2,2,6,4,2,2,0.8),
\end{gather}
and for the baryons they are
\begin{gather}
 (-,-,30,-,-,20,40,35,35,35,35,20,10,5,10).
\end{gather}
The widths for the squared mass are $(-,20,12)$ in units of $10^{-3}\GeV^2$. We solve the matching equations at the physical point and C103 first and minimize in their null space. Excluding penalties, the decay, baryon and $\eta$ sums on 99, 128 and 18 entries are $54.5,93.6,17.4$ for \emph{Loop} and $68.6,103.5,17.5$ for \emph{Poly}. The floors and unknown cross-correlations affect their interpretation.

\section{The short-range interaction}
\label{app:kernel}
For channel $i$ let $m_i,M_i,f_i$ be the meson mass, baryon mass and decay constant. In the channel order of Sec.~\ref{sec:two}, define
\begin{align}
 e_i&=(z^2+m_i^2-M_i^2)/(2z),\quad q_i^2=e_i^2-m_i^2,\nonumber\\
 n_i&=z-e_i+M_i,\quad r_i=q_i^2/n_i,\nonumber\\
 K_{ij}&=e_i e_j+r_i r_j/3,\nonumber\\
 K^{(4)}_{ij}&=e_i^2 e_j^2+q_i^2 q_j^2/3+2 e_i e_j r_i r_j/3 .
\end{align}
To separate the terms in the potential we write
\begin{align}
 V_{ij}&=\frac{\sqrt{n_i n_j}}{f_i f_j}
          \left[v^{(1)}_{ij}+v^{(2)}_{ij}+f_\tau v^{(4)}_{ij}\right],
 \label{eq:interaction}\\
 v^{(1)}_{ij}&=-\tfrac14 C_{ij}(2z-M_i-M_j),\nonumber\\
 v^{(2)}_{ij}&=2\mathcal X_{ij}-4D_{ij}(\bd)K_{ij},\nonumber\\
 -\tfrac14 v^{(4)}_{ij}
 &=D_{ij}(\boldsymbol h)K^{(4)}_{ij}
       +D_{ij}(\boldsymbol c)m_i^2m_j^2\nonumber\\
 &\quad+D_{ij}(\boldsymbol\ell)(m_i^2+m_j^2)K_{ij}.\nonumber
\end{align}
The trace factor is a choice of mass dependence,
\begin{equation}
 f_\tau=1-\rho\,\frac{\tau-\tau_{\rm D}}{\tau_{\rm C}-\tau_{\rm D}},
 \qquad \rho=0.7 .
 \label{eq:trace}
\end{equation}
It reduces the contribution of the fourth-order terms at C103. Its numerical effect is tested in Appendix~\ref{app:fit}.

\subsection{Flavor matrices}
In the order $(1,8,8,27)$ the change of basis from irreducible representations to channels is
\begin{equation}
 U=\frac{1}{\sqrt{40}}
 \begin{pmatrix}
 \sqrt{15}&-\sqrt{24}&0&-1\\
 -\sqrt{10}&-2&\sqrt{20}&-\sqrt6\\
 -\sqrt5&-\sqrt8&0&3\sqrt3\\
 \sqrt{10}&2&\sqrt{20}&\sqrt6
 \end{pmatrix}.
\end{equation}
Thus $C=U\diag(6,3,3,-2)U^T$. Write $D(a)=U\widehat D(a)U^T$ with singlet, octet and 27-plet blocks
\begin{align}
 \widehat D_1&=-3a_2+9a_3/2+a_4,\nonumber\\
 \widehat D_8&=a_4 I+
 \frac12\begin{pmatrix}-3a_2+a_3&-\sqrt5 a_1\\
 -\sqrt5 a_1&9a_2-a_3\end{pmatrix},\nonumber\\
 \widehat D_{27}&=a_2+a_3/2+a_4.
\end{align}
The off-diagonal entry of $\widehat D_8$ allows mixing even at exact symmetry. Given a normalized right null vector $r$ at a simple bound-state pole, we compare $|(U^Tr)_1|^2$ with $|(U^Tr)_2|^2+|(U^Tr)_3|^2$ in these phases. Rephase $U$ with the interaction when changing the channel conventions. The projections identify the multiplet at symmetry.

Summing over the octets removes the basis dependence \cite{Jido,BC}. A mixing angle, such as the $\Xi_c$--$\Xi'_c$ angle \cite{K}, requires a choice of two particular states and their matrix elements.

For the explicit breaking term take $\mathcal X=S_b \mathcal X' S_b/2$ with $S_b=\diag(1,-1,-1,1)$. Set $x=m_\pi^2$, $y=m_K^2$, $r_b=\sqrt{3/2}$ and $j=(5y-3x)/\sqrt{18}$. The symmetric matrix $\mathcal X'$ has upper triangle
\begin{align}
 \mathcal X'_{11}&=4(b_0+b_D)x,\quad \mathcal X'_{13}=4b_Dx/\sqrt3,\nonumber\\
 \mathcal X'_{12}&=r_b(b_D-b_F)(x+y),\nonumber\\
 \mathcal X'_{14}&=r_b(b_D+b_F)(x+y),\nonumber\\
 \mathcal X'_{22}&=(4b_0+6b_D+2b_F)y,\quad \mathcal X'_{24}=0,\nonumber\\
 \mathcal X'_{23}&=j(b_D+3b_F),\quad \mathcal X'_{34}=j(b_D-3b_F),\nonumber\\
 \mathcal X'_{33}&=4[3b_0(4y-x)+b_D(16y-7x)]/9,\nonumber\\
 \mathcal X'_{44}&=(4b_0+6b_D-2b_F)y .
\end{align}
We fix $(b_0,b_D,b_F)=(-0.43,0.08,-0.27)\GeV^{-1}$ \cite{Guo}. The use of the on-shell squared masses here and of a quark mass expansion in $\bd$ specifies the convention for higher orders.

\subsection{Subtracted two-body loop}
For each channel let $s=z^2$, $\sigma_\pm=(M\pm m)^2$, and
\begin{align}
 q&=\frac{i}{2z}\sqrt{(\sigma_+-s)(s-\sigma_-)},\nonumber\\
 \mathcal L(z,q)&=\frac{e}{z}\log\frac{m^2}{M^2}
 +\frac{2q}{z}\left(\log\frac{e+q}{m}\right.\nonumber\\
 &\hspace{21mm}\left.+\log\frac{z-e+q}{M}-i\pi\right).
\end{align}
We take $q$ positive imaginary below threshold on the first sheet and continue from that interval. In the lower half-plane on the adjacent sheet we use $-q$. The subtracted loop is
\begin{equation}
 16\pi^2 G_i=\mathcal L_i(z,q_i)-\mathcal L_i(M_N,q_i^{\rm I}(M_N)).
\end{equation}
The scattering amplitude in length units is $-\Amp/(8\pi z)$. For the momentum-space calculation we rephase $V$ to $S_b V S_b$ so that all vertices use the convention of Table~\ref{tab:born}.

\section{Exchange in finite and infinite volume}
\label{app:dynbox}
\subsection{The two spectator choices}
For this calculation we use the phases $S_b$ of Appendix~\ref{app:kernel}. Let $\mathbf p,\mathbf k$ be the c.m. spectator momenta of mesons $i,j$. Write $\omega_i=\sqrt{m_i^2+\mathbf p^2}$, $b_i=\sqrt{M_i^2+\mathbf p^2}$, with $\mathbf k$ for channel $j$, and define
\begin{align}
 r&=\sqrt{M_a^2+(\mathbf p+\mathbf k)^2},\quad
 d_i=E-\omega_i-b_i,\nonumber\\
 \Delta_3&=E-\omega_i-\omega_j-r,\qquad
 \Delta_i=b_i-\omega_j-r .
 \label{eq:time3}
\end{align}
The crossed graph is
\begin{align}
 X_{ij}(\mathbf p,\mathbf k)
 &=\sum_a U_{aij}\frac{\gamma_i\gamma_j F_iF_j}
 {2r\Delta_3}
 (\boldsymbol\sigma\cdot\mathbf u_i)
 (\boldsymbol\sigma\cdot\mathbf u_j),\nonumber\\
 \mathbf u_i&=\sqrt{n_i n_a}
 \left(\frac{\mathbf p+\mathbf k}{n_a}-\frac{\mathbf p}{n_i}\right),\nonumber\\
 n_i&=b_i+M_i,\quad n_a=r+M_a,\quad
 \gamma_i=\frac{M_i+M_a}{\sqrt{12}\,f_j},\nonumber\\
 F_i&=\exp\frac{b_i^2-(\omega_j+r)^2}{2\Lambda_v^2}.
 \label{eq:x3}
\end{align}
Interchange $i,\mathbf p$ with $j,\mathbf k$ for the other vertex. The two axial couplings are $D_A=0.80$, $F_A=0.46$ and $\Lambda_v=0.80\GeV$. The $U_{aij}$ are those in Table~\ref{tab:born}. Keeping the spin product before projection retains its term proportional to $i\boldsymbol\sigma\cdot(\mathbf p\times\mathbf k)$.
Here $n_i=b_i+M_i$ is evaluated at the spectator momentum. On the exchanged baryon pole $F_i=F_j=1$. We use the pseudoscalar form of the vertex there, where it agrees with the derivative coupling. We absorb short-distance differences into the fitted contacts. There is no additional on-shell Born term in the box.

For a spectator that returns unchanged one obtains a self-energy. Let $C_{ija}$ be the sum of the squared charge couplings for $B_i\to\phi_j B_a$ in the normalization of $U$. With $\dd\mu_j=\dd^3\mathbf k/[(2\pi)^3 2\omega_j]$ we use
\begin{equation}
 \Sigma_i^R=
 \sum_{ja}\int\dd\mu_j\,
 \frac{C_{ija}\gamma_i^2 F_i^2\,\mathbf u_i^2}
 {2b_i\,2r}\frac{d_i^2}{\Delta_i^2\Delta_3}.
 \label{eq:self3}
\end{equation}
The last factor follows from subtracting the value and the derivative of $1/(\Delta_i+d_i)$ at $d_i=0$. Thus the stable baryon pole and its residue retain their input values. For $\pi\Sigma$ with $a=\Lambda$ the two coefficients are equal, $C_{11\Lambda}=U_{\Lambda11}=4D_A^2$. Both terms are required for the square of a Bose-symmetric decay amplitude. For $a=\Sigma$ they have opposite signs, $C_{11\Sigma}=-U_{\Sigma11}=24F_A^2$.

\begin{table}[!tbp]
\caption{Nonzero upper-triangular crossed couplings in Eq.~(\ref{eq:x3}). We suppress the subscript on $D_A,F_A$ and set $r_D=D^2-F^2$, $s_D=D^2-9F^2$.}
\label{tab:born}
\begin{ruledtabular}
\begin{tabular}{ccr@{\hskip 5mm}ccr}
$ij$ & $a$ & $U_{aij}$ & $ij$ & $a$ & $U_{aij}$\\\hline
11 & $\Sigma$ & $-24F^2$ &23 & $N$ & $\sqrt2 s_D$\\
11 & $\Lambda$ & $4D^2$ &24 & $\Sigma$ & $9 r_D$\\
12 & $N$ & $3\sqrt6 r_D$ &24 & $\Lambda$ & $s_D$\\
13 & $\Sigma$ & $4\sqrt3 D^2$ &33 & $\Lambda$ & $4D^2$\\
14 & $\Xi$ & $3\sqrt6 r_D$ &34 & $\Xi$ & $\sqrt2 s_D$
\end{tabular}
\end{ruledtabular}
\end{table}

For a fixed charge of $B_i$, write $b,m,a$ for unit-normalized flavor matrices of $B_i,\phi_j,B_a$ in the octets. The real vertex is
\begin{equation}
 g_{bma}=\sqrt6\,\tr\!\left\{a^\dagger
 [(D_A+F_A)m^\dagger b+(D_A-F_A)b m^\dagger]\right\}.
\end{equation}
Use the usual matrix units off the diagonal and $(1,-1,0)/\sqrt2,(1,1,-2)/\sqrt6$ on the diagonal. Summing $|g_{bma}|^2$ over charges of $m,a$ gives $C_{ija}$, independent of the charge chosen for $b$. The recoupling satisfies $U_{aij}^2\le C_{ija}C_{jia}$. We checked this inequality in every channel and verified that $\sum_{ja}C_{ija}$ is independent of $i$.

\subsection{Boosts and subtractions}
In the box the meson momenta are $2\pi\mathbf n/L$ in the lattice frame. Boost each on-shell meson to the c.m. frame at the trial energy, with total lattice momentum $2\pi\mathbf n_{P}/L$. The sum replacing $\int\dd\mu_i$ has weights $\mu_i^L=1/(2\omega_i^{\rm lab}L^3)$. With $w_i=\mu_i^L/(2b_i)$ and $h_s(\mathbf p)=\exp(-\mathbf p^2/\Lambda_s^2)$, $\Lambda_s=0.55\GeV$, form
\begin{align}
 A_L&=\diag(d-\Sigma_L^R)-\sqrt w X\sqrt w,\nonumber\\
 (B_L)_{i\mathbf p,j}&=\delta_{ij}\sqrt{w_i}\,
 h_s(\mathbf p)/h_s(q_i),\nonumber\\
 T_0&=G-R_{0,\infty}.
 \label{eq:dynbox}
\end{align}
For the boost, let $\mathbf l=2\pi\mathbf n/L$, $\gamma=\sqrt{1+\mathbf P^2/E^2}$. The c.m. pion or other spectator has momentum
\begin{equation}
 \mathbf p=\mathbf l+\frac{\mathbf P}{E}
 \left[\frac{\mathbf l\cdot\mathbf P}{E(1+\gamma)}
            -\sqrt{m_i^2+\mathbf l^2}\right].
\end{equation}
We boost both spectators with the same velocity. At $\Delta_3=0$ the third particle carries precisely the remaining laboratory momentum. The choice of intermediate c.m. kinematics away from that surface defines the moving-frame model. In particular the analytic mass subtractions are made in these same variables. The free source integral in $T_0$ is diagonal, with entries
\begin{equation}
 R_{0,\infty;i}(z)=
 \int\frac{\dd\mu_i}{2 b_i}\,
 \frac{h_s(\mathbf p)^2}{h_s(q_i)^2}
 \frac{1}{z-\omega_i-b_i}.
\end{equation}
Subtracting the on-shell numerator from the radial integrand isolates the pole analytically. Its discontinuity cancels that of $G_i$ in $T_0$. In the infinite-volume $S$ wave, $X$ is averaged over the relative angle, and the spin cross product integrates to zero. In the finite volume the relative angle takes its discrete values before any elimination.
When the octet vertices vanish the infinite-volume source loop is exactly $G$.

In O we perform both subtractions in Eq.~(\ref{eq:self3}) on the finite sum. This takes the stable-particle pole data as inputs for each momentum. Applying instead the counterterms of the corresponding integral leaves a difference in the box. At zero lattice momentum the on-shell self-energy differences for $\Sigma,N,\Lambda,\Xi$ are $0.612,0.983,0.316,0.092\MeV$. At the fixed fitted parameters the maximum change among the fourteen levels is $0.702\MeV$, and $(\chi^2_{14},\chi^2_{20})=(16.19,24.50)$. Subtracting the rest energy difference times $M_i/b_i$ to match the input rest masses reduces the largest change to $0.351\MeV$ and yields $(16.03,19.79)$. This ambiguity in comparing to single-hadron inputs exceeds the numerical error of the momentum sum.

\subsection{Spin and the lowest three-body mode}
For the irrep of the intrinsic negative-parity spinor, represent a map from its row spinor by $a+i\boldsymbol\sigma\cdot\mathbf b$. Under a cubic transformation $R$ fixing $\mathbf n_{P}$, $a$ is invariant and $\mathbf b\to(\det R)R\mathbf b$. At a representative momentum use all axes fixed by its stabilizer. Rotate them to the orbit and normalize by the square root of the multiplicity. This projects the momentum matrix without a truncation of the angular dependence of the exchanged propagator.
The construction agrees with direct projection of the full Pauli matrices to $10^{-15}\GeV$ in tests with $\mathbf n^2\le 2,4,6$.

Each additional $P$-wave column has the same radial factor as $B_L$ and a map linear in momentum. For $J=1/2$ one such map is $(\boldsymbol\sigma\cdot\mathbf p)(\boldsymbol\sigma\cdot\widehat{\mathbf P})$ at nonzero total momentum. The orthogonal linear maps are the $3/2$ components. Normalize the angular average of the half spin trace of their squared norm to $\mathbf p^2$. The moving spinor blocks for $\mathbf n_{P}^2=1,2,3$ have $1,2,1$ such $3/2$ maps, respectively. For $G_{1g}(0)$ the $1/2$ map is proportional to $\boldsymbol\sigma\cdot\mathbf p$. The conjugate $F_1(3),F_2(3)$ blocks give a pair of equal eigenvalues for each $3/2$ root. The short matrices for each copy are
\begin{equation}
 V_J=10^3\GeV^{-2}\begin{pmatrix}p_{J1}&p_{J3}\\p_{J3}&p_{J2}\end{pmatrix} ,
 \quad |p_{Ji}|\le 1.
\end{equation}
The matching subtraction is $q_i^2G_i-R^{(P)}_{0,\infty;i}$ with an extra $\mathbf p^2$ in the integrand of $R^{(P)}_{0,\infty;i}$. We fit these six coefficients only on D200.

At $\mathbf l_1=\mathbf l_2=0$ let $g_0^2$ be the coefficient of $1/\Delta_3$ in the unsubtracted diagonal self-energy for this single $\pi\pi\Lambda$ mode. The exchange has the same coefficient after multiplication by the two square-root weights. The identity
\begin{equation}
 \frac{1}{\Delta_3}+\frac{d_i^2}{\Delta_i^2\Delta_3}
 =\frac{2}{\Delta_3}+\frac{\Delta_3}{\Delta_i^2}
 -\frac{2}{\Delta_i}
\end{equation}
gives an explicit auxiliary row with diagonal $\Delta_3$ and off-diagonal $\lambda\sqrt{2g_0^2}$ in the moving spinor irrep. The last two regular terms stay in the two-body block. Eliminating this row at $\lambda=1$ recovers the original matrix. At rest the derivative vertex vanishes for this configuration, and the collinear configuration has zero projection in the two $F$ irreps. Free combinations decoupled from the retained sources have to be treated separately in a larger level analysis.

For two pions at rest in the lattice frame the free c.m. energy is
\begin{equation}
 E_{00}=\sqrt{(2m_\pi+\sqrt{M_\Lambda^2+\mathbf P^2})^2-\mathbf P^2}.
\end{equation}
For $\mathbf n_{P}^2=1,2,3$ the free energies are 1550.89, 1561.16 and $1571.05\MeV$. In O, increasing $\lambda$ from zero to one raises the corresponding roots by 0.09, 0.16 and $0.20\MeV$ and lowers the lowest $\ps$-like roots by 0.08, 0.14 and $0.18\MeV$, respectively.

We eliminate the high modes by a Cholesky factorization of the negative of their subblock. The low space includes free energies up to $1605\MeV$ in the spinor calculation and $1665\MeV$ for the additional representations. We interpolate the resulting matrices at 56 and 34 Chebyshev points, respectively. Energy intervals starting at $1290\MeV$ end at $1589,1539.92,1554,1560\MeV$ for $\mathbf n_{P}^2=0,1,2,3$. The extra blocks use $1510$ to $1653\MeV$ and $1500$ to $1566\MeV$. Within these intervals we take ordered roots, in the order of Table~\ref{tab:alllevels}. The $G_{1g}$ search begins above the single $\Lambda$. A separate calculation with the explicit row covers the first three-particle energies of the moving blocks.
We use $\mathbf n^2\le30$. For O, reducing the cutoff to 22 changes the fitted levels by at most $0.0008\MeV$. A direct calculation without interpolation agrees with the 20 energies within $10^{-8}\MeV$ at 30.

\subsection{Independent interactions}
Let $r$ now use the $\Lambda$ mass and both spectators be pions. With $\Lambda_3=0.45\GeV$, use
\begin{align}
 H_3(\mathbf p,\mathbf k)&=\frac{\mathcal N}{\Lambda_3^2}
 e^{-(\mathbf p^2+\mathbf k^2+\mathbf p\cdot\mathbf k)/\Lambda_3^2}
 \boldsymbol\sigma\cdot(\mathbf p+\mathbf k),\nonumber\\
 \Omega_3(z)&=\frac12\int\dd\mu_p\dd\mu_k\,
  \frac{H_3^\dagger H_3}{2r\Delta_3},\nonumber\\
 Y_3(\mathbf p)&=\sqrt{C_{11\Lambda}}\gamma_1
 \int\dd\mu_k\,
 \frac{F_1(\boldsymbol\sigma\cdot\mathbf u_1)H_3}{2r\Delta_3}.
 \label{eq:source3}
\end{align}
At complex momenta a dagger on a vertex means the analytic continuation of the adjoint at real momenta. The factor $1/2$ for identical pions cancels against two contractions in $Y_3$. Normalize $\Omega_3(2m_\pi+M_\Lambda)=-1$ in infinite volume on D200, which gives $\mathcal N=703.938$. Use the same normalization at all masses. A fifth column $\sqrt{w_1}Y_3$ enters $B_L$ in channel 1, and $\Omega_3$ is appended to $T_0$. Integrals become sums for both quantities. The new interaction in source indices 1 and 5 is
\begin{equation}
 \delta V_{\{1,5\}}=
 \begin{pmatrix}0&s\,t_3\\s\,t_3&s^2 w_3\end{pmatrix},\qquad
 s=\frac{m_K^2-m_\pi^2}{(m_K^2-m_\pi^2)_{\rm D}}.
 \label{eq:delta3}
\end{equation}
Both terms vanish at symmetry by construction. 
For the alternative interaction of Table~\ref{tab:coeff} the vector in Eq.~(\ref{eq:pair}) is $(-0.183913,-0.128316,0.656139,0)^T$.

\subsection{A normalization check on the real axis}
Let $\mathcal T_{22}$ denote the full on-shell amplitude in the two open channels, and $\mathcal T_{32}$ the amplitude into $\pi\pi\Lambda$ with both spectator assignments. For energies above both stable thresholds and below $\pi\pi\Sigma$, use the lower rim and put $\rho_i=q_i/(8\pi E)$ with positive $q_i$. The cut equation in this convention reads
\begin{align}
 \mathcal I_3&=-\im\mathcal T_{22}^{-1}-\diag(\rho_1,\rho_2)\nonumber\\
 &=\frac1{128\pi^3}\int_{\rm Dalitz}\dd\omega_p\dd\omega_k\,
 \tfrac12\tr_{\rm spin}(\mathcal A^\dagger\mathcal A),\nonumber\\
 \mathcal A&=\mathcal T_{32}\mathcal T_{22}^{-1}.
 \label{eq:flux3}
\end{align}
The two-body contribution cancels on multiplying the discontinuity by the inverse amplitudes. The remaining phase-space weight includes $1/2$ from the imaginary part of the resolvent and $1/2!$ from the identical particles. The upper-rim definition reverses the sign on the imaginary part.
In O the two sides agree within $7\times10^{-9}$ in relative matrix norm at $1449\MeV$ at the physical point and at $1568\MeV$ on D200. The interference reduces the $\ps$ diagonal entry by $1.89\%$ and $6.93\%$, respectively. Crossing the three-particle cut as well as the $\ps$ cut moves the narrow physical pole of O by $0.054\MeV$.

\subsection{Continuation and checks of the sheet}
For the radial integral use Gauss--Legendre nodes $x\in[0,1]$ with
\begin{equation}
 q=e^{i\varphi}\frac{a x}{1-(1-a/b)x},
 \quad a=0.5\GeV,\quad b=3\GeV .
\end{equation}
In the lower half-plane we rotate up and add a point at $q=-q_{\ps}^{\rm I}$ with weight $-iq/(4\pi z)$ to cross the $\ps$ cut. We continue the two zeros in small steps, reducing the step as the poles approach. Near the real collisions we instead solve for the double zero in $\kappa$, with
$z=\sqrt{m_\pi^2-\kappa^2}+\sqrt{M_\Sigma^2-\kappa^2}$.
We locate each threshold crossing separately at $\kappa=0$.

For the four poles of Table~\ref{tab:exchange} the change of phase of the full determinant on a $3\MeV$ circle is $4\pi$. We retain the exchange determinant and the propagator factors in counting its zeros. If $H$ denotes the dressed external vertices, the singular part of the amplitude is $H(1-V\Gamma_\infty)^{-1}V H^T$. The norm of the double-pole coefficient,
\begin{equation}
 \frac{2H\,\mathrm{adj}(1-V\Gamma_\infty)V H^T}
      {\Dpole_{zz}(z_*)},
\end{equation}
lies between $4.65$ and $4.83\GeV^2$. Increasing the radial order from 22 to 30 on reversing the path moves the critical pion masses by less than $0.001\MeV$.

For the initial physical-sheet check the limits in MeV are
\begin{align}
 E_{\mathrm{th},1}-255&\le\re z\le\max(E_{\mathrm{th},1}+145,E_{\mathrm{th},2}+75),\nonumber\\
 0.2&\le-\im z\le180 ,
\end{align}
where $E_{\mathrm{th},i}=m_i+M_i$. The wider window replaces 145 and 180 by 250. For $\Oc$ and both signs the wider numerical count vanishes at 64 mass inputs and 90 samples along the open and closed paths, including repetitions. At C103 the count also vanishes when the $a^2$ term is multiplied by $j/16$, $j=0,\ldots,16$. Poles outside the contours or between the sampled masses remain possible.

\section{Fit inputs and numerical tests}
\label{app:fit}
\subsection{Lattice levels}

Table~\ref{tab:alllevels} gives the D200 data, predictions and marginal errors. We follow the free-pair assignments of the release \cite{Skinner} for the covariance. For example, a pair with lattice momentum indices of squared lengths $l,n$ has free c.m. energy
\begin{align}
 (E^{\rm free})^2={}&\left(\sqrt{m^2+l p_L^2}+\sqrt{M^2+n p_L^2}\right)^2
 \nonumber\\
 &-\mathbf n_{P}^2 p_L^2,\qquad p_L=2\pi/L .
\end{align}
For the first fourteen levels the assignments, in frame order, are
\begin{align}
 &(P_{00},P_{00},K_{00}),\ (P_{01},K_{01},K_{10},K_{10}),\nonumber\\
 &(P_{02},K_{02},K_{02}),\ (P_{03},K_{03},K_{03},K_{12}),
 \nonumber
\end{align}
where $P$ denotes $\ps$ and $K$ denotes $\kb$. The fourth rest level uses $P_{11}$. The condition number of the twenty-level shift covariance is 510.

\subsection{Physical observables}

At the physical point we undo the phase change $S_b$ on the external legs. In the light isoscalar block we iterate the full amplitude with the difference between the charge-dependent and isospin-averaged loops. This prevents a second iteration of the common loop. The heavy and three-particle channels retain isospin-averaged masses. The ratio of three-body loss to the two-body inelastic weight is about $3\times10^{-4}$ in O at the charged threshold.

\begin{table}[t]
\small
\caption{D200 energies for $\Oc$. Entries are in MeV except for the level index $j$ and the marginal residual $r=(E_c-E_{\rm lat})/\sigma$. The error $\sigma$ refers to the shift from the free energy. Horizontal rules separate the common fourteen levels, the additional six fitted levels and the three trial assignments. Labels follow Ref.~\cite{Skinner}.}
\label{tab:alllevels}
\begin{ruledtabular}
\renewcommand{\arraystretch}{0.98}
\setlength{\tabcolsep}{3.3pt}
\begin{tabular}{lrrrrr}
Irrep & $j$ & $E_{\rm lat}$ & $\sigma$ & $E_c$ & $r$\\\hline
$G_{1u}(0)$&0&1374.27&1.83&1378.11&$2.10$\\
$G_{1u}(0)$&1&1446.36&6.40&1440.01&$-0.99$\\
$G_{1u}(0)$&2&1494.86&7.90&1496.05&$0.15$\\
$G_{1}(1)$&1&1381.27&2.37&1382.64&$0.58$\\
$G_{1}(1)$&2&1451.92&5.59&1446.91&$-0.90$\\
$G_{1}(1)$&3&1500.76&3.71&1496.82&$-1.06$\\
$G_{1}(1)$&4&1517.41&5.09&1520.73&$0.65$\\
$G(2)$&1&1389.37&2.52&1386.90&$-0.98$\\
$G(2)$&2&1450.13&3.32&1451.66&$0.46$\\
$G(2)$&3&1505.85&2.56&1505.26&$-0.23$\\
$G(3)$&1&1387.70&3.34&1390.93&$0.97$\\
$G(3)$&2&1455.42&2.65&1455.17&$-0.09$\\
$G(3)$&3&1515.35&3.15&1515.12&$-0.07$\\
$G(3)$&4&1526.00&3.83&1533.49&$1.96$\\\hline
$G_{1u}(0)$&3&1566.04&8.01&1559.20&$-0.85$\\
$G_{1g}(0)$&1&1598.38&1.89&1597.44&$-0.50$\\
$F_{1}(3)$&0&1547.97&0.59&1548.05&$0.12$\\
$F_{2}(3)$&0&1548.24&0.52&1548.05&$-0.38$\\
$F_{1}(3)$&1&1556.73&0.43&1556.77&$0.11$\\
$F_{2}(3)$&1&1556.50&0.47&1556.77&$0.59$\\\hline
$G(2)$&4&1538.86&0.57&1527.71&$-19.42$\\
$G(2)$&5&1539.12&0.35&1538.15&$-2.76$\\
$G(2)$&6&1539.33&1.91&1542.43&$1.62$\\
\end{tabular}
\end{ruledtabular}
\end{table}

For Table~\ref{tab:charge} we use the following phases. In the $\pi^+\Sigma^-,\pi^0\Sigma^0,\pi^-\Sigma^+$ basis, the columns for $I=0,1,2$ are
\begin{equation}
 (1,-1,1)^T/\sqrt3,\quad(1,0,-1)^T/\sqrt2,\quad
 (1,2,1)^T/\sqrt6 .
\end{equation}
For $K^-p,\bar K^0 n$ take $(1,\pm1)^T/\sqrt2$ in order of increasing isospin. The $K\Xi$ loop is averaged over charges. Each loop uses the common isospin-averaged nucleon subtraction point and the particle masses in that charge channel. We use $m_{\pi^\pm}=139.570$, $m_{\pi^0}=134.977$, $m_{K^-}=493.677$, $m_{\bar K^0}=497.611\MeV$ and the physical baryon masses. The $I=2$ interaction is the repulsive WT term with $C=-2$.

In the isovector block $(\ps,\kb,\pi\Lambda)$ set the inverse interaction to $-H_1/(8\pi z)$ and subtract the real part of the three diagonal isovector loops at the $K^-p$ threshold. We retain mixing through the charge splittings when inverting the full matrix. The six independent real entries of $H_1$ in GeV have absolute values at most 1.
The entries are given in Table~\ref{tab:coeff}. We restore isospin symmetry for the pole paths.

Let $a_p=-\Amp_{K^-p,K^-p}/(8\pi z)$ at threshold, with units of inverse energy. For reduced mass $\mu$ and fine-structure constant $\alpha_{\rm em}$ we use the resummed relation \cite{MRR,Deser}
\begin{equation}
 \epsilon_{1s}+i\Gamma_{1s}/2
 =\frac{2\alpha_{\rm em}^3\mu^2 a_p}
 {1+2\alpha_{\rm em}\mu(\log\alpha_{\rm em}-1)a_p}.
\end{equation}
Writing $w_j=q_j|\Amp_{j,K^-p}|^2$ for the three pion--sigma charges followed by $\pi^0\Lambda$, we take $R_c=(w_1+w_3)/\sum_j w_j$, $R_n=w_4/(w_2+w_4)$ and $\gamma=w_1/w_3$. At $98\MeV/c$ laboratory momentum we multiply the neutral final-state cross sections $w_j/(16\pi z^2q_{\rm in})$ by the focusing estimate $C_\eta=2\pi\eta/(1-e^{-2\pi\eta})$, $\eta=\alpha_{\rm em}\mu/q_{\rm in}$. The asymmetric systematic error on the $\pi^0\Sigma^0$ cross section is replaced by its average magnitude. We neglect beam smearing, radiative channels and final-state electromagnetism.

\subsection{Contact parameters and fit function}
The common couplings have the mass dependence
\begin{equation}
 \Lchi\bd_0=Y^T\Phi,\qquad
 \Phi=(1,\tau,\tau^2,I_2,\tau^3,\tau I_2,I_3)^T.
 \label{eq:y}
\end{equation}
\begin{table}[t]
\caption{The seven physical inputs and the predictions of $\Oc$. The two cross sections are for a $K^-$ laboratory momentum of $98\MeV/c$.}
\label{tab:charge}
\begin{ruledtabular}
\begin{tabular}{lrr}
Observable & Input & $\Oc$\\\hline
$\epsilon_{1s}$ (eV) \cite{Hyd} &$-303\pm17.2$&$-307.5$\\
$\Gamma_{1s}$ (eV) \cite{Hyd} &$607\pm62.3$&628.4\\
$R_c$ \cite{Tov,Now} &$0.664\pm0.011$&0.660\\
$R_n$ \cite{Tov,Now} &$0.189\pm0.015$&0.187\\
$\gamma$ \cite{Tov,Now} &$2.36\pm0.04$&2.360\\
$\sigma_{\pi^0\Sigma^0}$ (mb) \cite{AMA} &$42.8\pm2.66$&41.39\\
$\sigma_{\pi^0\Lambda}$ (mb) \cite{AMA} &$31.0\pm1.30$&30.95\\
\end{tabular}
\end{ruledtabular}
\end{table}

Only the first four rows of $Y$ are nonzero. Writing $\mathcal P_8=N^T\Phi$, the two signs in Eq.~(\ref{eq:pair}) replace $Y$ by $Y\pm N\bv^T$. We impose $N^TY\bv=0$ and bound the absolute value of every dimensionless coefficient by one at $\Lchi=0.8\GeV$. The norm squared is then the same for the two signs, including when the constant row is dropped. For $\Oc$ the two full norms are 2.375. The direction was chosen using the first-order change of $m_{K*}+0.086\,m_{\pi*}$ on \emph{Loop}. The final zeros were obtained from the full equation.

The numerical coefficients in Table~\ref{tab:coeff} use GeV as the unit of energy. The constant and linear parts of $f_\tau$ enter the coefficient bound separately. The bound measures coefficient size in the chosen basis. It gives no convergence estimate at the heavy C103 masses.

\begin{table*}[tb]
\caption{Coefficients for the central fit, the second target and the central target with independent three-particle interactions. The first four rows give $Y$ in Eq.~(\ref{eq:y}). The next three rows are in $\GeV^{-3}$. The rows $H_{\rm d}$ and $H_{\rm o}$ give the diagonal and the entries $12,13,23$ of $H_1$ in GeV. The two $P$ waves use the convention of Appendix~\ref{app:dynbox}. Entries are rounded.}
\label{tab:coeff}
\centering
\setlength{\tabcolsep}{3pt}
\renewcommand{\arraystretch}{1.05}
\resizebox{0.995\textwidth}{!}{%
\begin{tabular}{lrrrrrrrrrrrr}\hline\hline
 & \multicolumn{4}{c}{$\Oc$ at $(190,485)\MeV$} & \multicolumn{4}{c}{With $(t_3,w_3)=(-0.75,0.25)$} & \multicolumn{4}{c}{Second target $(205,502)\MeV$}\\
 & 1&2&3&4&1&2&3&4&1&2&3&4\\\hline
$1$ & $-0.856900$ & $0.612823$ & $0.236151$ & $-0.858870$ & $-0.722230$ & $0.637810$ & $0.235460$ & $-0.637562$ & $-1.000000$ & $-0.421277$ & $-0.346188$ & $-1.000000$\\
$\tau$ & $0.254156$ & $-1.000000$ & $-0.009900$ & $0.024941$ & $0.181529$ & $-1.000000$ & $-0.244981$ & $0.084446$ & $0.945642$ & $1.000000$ & $0.834244$ & $1.000000$\\
$\tau^2$ & $0.146979$ & $0.528796$ & $0.084230$ & $0.492532$ & $0.310824$ & $0.546713$ & $0.150529$ & $0.448071$ & $-0.006445$ & $-0.495275$ & $-0.346279$ & $-0.039095$\\
$I_2$ & $-0.533993$ & $-0.412484$ & $-0.479548$ & $-0.868368$ & $-0.817353$ & $-0.535760$ & $-0.348379$ & $-1.000000$ & $-1.000000$ & $0.031346$ & $-0.191127$ & $-1.000000$\\\hline
$h$ & $1.275096$ & $-0.770152$ & $-0.516368$ & $0.865688$ & $1.275098$ & $-0.022002$ & $-0.009958$ & $0.810688$ & $1.275098$ & $0.131796$ & $-0.086429$ & $0.128050$\\
$\ell$ & $0.531712$ & $0.943635$ & $-0.543672$ & $0.056815$ & $0.394006$ & $0.624036$ & $-0.530414$ & $0.207104$ & $0.112615$ & $0.257985$ & $-0.287563$ & $0.274540$\\
$c$ & $-0.184384$ & $0.121974$ & $1.275098$ & $0.439844$ & $-0.701431$ & $-0.095352$ & $1.275098$ & $-0.259615$ & $-0.442035$ & $0.473243$ & $0.773902$ & $0.269727$\\
$\omega$ & $0.330250$ & $-0.999991$ & $-0.406383$ & $-0.474124$ & $-0.202952$ & $-1.000000$ & $-0.471875$ & $-0.109342$ & $0.429267$ & $-1.000000$ & $-0.134774$ & $0.009135$\\\hline
$H_{\rm d}$ & $-0.073276$ & $0.097373$ & $0.190848$ &  & $-0.090145$ & $0.072993$ & $0.165645$ &  & $-0.065235$ & $0.112304$ & $0.233296$ & \\
$H_{\rm o}$ & $0.106351$ & $0.226991$ & $-0.360297$ &  & $0.123628$ & $0.220122$ & $-0.348763$ &  & $0.104503$ & $0.215030$ & $-0.366460$ & \\\hline
$P_{1/2}$ & $-0.004497$ & $0.068003$ & $0.108783$ &  & $0.006889$ & $0.078119$ & $0.120191$ &  & $0.014250$ & $0.086359$ & $0.127755$ & \\
$P_{3/2}$ & $-0.047824$ & $-0.121058$ & $0.155237$ &  & $-0.039691$ & $-0.127954$ & $0.167014$ &  & $-0.035225$ & $-0.131424$ & $0.172839$ & \\
\hline\hline\end{tabular}}
\end{table*}

The minimized function is
\begin{align}
 {\cal L}_{\rm fit}={}&\chi^2_{20}+\chi^2_{\rm P}+P_z+0.6^2 P_{\rm reg}
 +\sum_{J,j}(p_{Jj}/0.25)^2 ,\nonumber\\
 P_{\rm reg}={}&0.35^2\left[\frac{\|\bd_{\rm D}-\bd_{\rm ref}\|^2}{0.30^2}
 +\frac{\|\boldsymbol h\|^2+\|\boldsymbol\ell\|^2+\|\boldsymbol c\|^2}{0.40^2}
 \right]\nonumber\\
 &+0.45^2\|Y'\|_F^2+\|\boldsymbol\omega\|^2
 +\sum_{i\le j}(H_{1,ij}/2)^2.
\end{align}
Here $Y'$ omits the constant row, $\bd_{\rm D}$ precedes the spacing shift, and $\bd_{\rm ref}=(-0.36,0.09,0.10,-0.59)\GeV^{-1}$ \cite{Guo}. The pole penalty $P_z$ is a sum of squares for the real and imaginary parts of $z_b,z_n$. Fit 16 of Refs.~\cite{Pitt,file} provides the centers $1373.36-82.46i$ and $1423.39-19.67i$ in MeV. The real and imaginary parts have scales of 30 and $30\MeV$ for the broad pole and 7 and $8\MeV$ for the narrow pole. The respective bounds in MeV are $[1320,1435]$, $[-155,-35]$, $[1400,1434]$ and $[-45,-5]$. The trial double pole is at least $3\MeV$ from either of the two light thresholds in real part, between them, with $10\le-\im z_*/\mathrm{MeV}\le119$.

The 38 common parameters comprise 16 entries of $Y$, 12 fourth-order couplings, four spacing shifts and six isovector entries. The six $P$-wave couplings and six real pole coordinates complete the fit. There are three C103 level conditions, one virtual-state equation, four real equations for the two physical poles and four for the double pole. We use sequential quadratic programming, with level derivatives from implicit differentiation of Eq.~(\ref{eq:secular}). We update a local energy expansion of the smooth integral kernel during the search and restore the constraints with direct quadrature. In O, increasing the radial and angular orders from $(30,16)$ to $(44,22)$ changes $\chi^2_{20}$ by less than $0.001$. The $\Oc$ fit uses $(30,16)$ for the final projection.

\subsection{Restrictions at symmetry}
Below threshold we work in the representation basis with $1+\sqrt{-\Gamma_\infty}V\sqrt{-\Gamma_\infty}$. At $\bu_{\rm S}$ the singlet entry must be nonpositive at $10\MeV$ binding and nonnegative at $20\MeV$. For the smaller octet eigenvalue we use $24$ and $80\MeV$. At $m_\pi=m_K=490,550,610,665\MeV$ both quantities must be nonpositive at $10\MeV$ binding.

To restrict the high-energy interaction define
\begin{equation}
 W(E_g)=\frac{f_\pi^2}{2M_N}U^TV(E_{\mathrm{th},1}+E_g)U .
\end{equation}
We test the continuum \emph{Loop} interaction at $\bu_{\rm S}$ and at seven more symmetric masses, 460, 500, 540, 580, 620, 665 and $713.42\MeV$. At $E_g=270\MeV$ the upper limits are $-0.35\GeV$ on $W_{11}$ and $-0.10\GeV$ on each of $W_{22}$ and $W_{33}$. For the weaker test in Table~\ref{tab:width} we set $E_g=200\MeV$ and use $-0.10\GeV$ for the singlet and $0.50\GeV$ for each octet entry. In $\Oc$ we also evaluate $W(270\MeV)$ at the C103 lattice spacing and require
\begin{equation}
 W_{11}\le-0.35\GeV,\qquad
 \lambda_{\max}(W_8)\le-0.80\GeV .
 \label{eq:extraC}
\end{equation}
The latter condition on the two-dimensional octet block is independent of the basis used for the two octets. Replacing $-0.80$ by $-0.35$ or $-1.20$ in GeV gives $\chi^2_{14}=15.96$ or 16.30, respectively, after refitting.

\subsection{Sensitivity to the spacing correction}
\label{app:spacing}
Widening the lower bound on $\omega_2$ from $-1$ to $-1.2$ leaves the original solution feasible, with $\chi^2_{14}=16.11$ and the same two assignments. The bound matters if we move the coefficient itself. Holding the other coefficients fixed and setting $\omega_2=-1.2$ raises $\lambda_{\max}(W_8)$ from $-0.800$ to $-0.348\GeV$. The C103 singlet equation $1-V_1\Gamma_{1,L}=0$ at $2136.2\MeV$ then has residual $-0.0673$. This follows from $1-V_1^{\rm new}/V_1^{\rm old}$ since the loop stays fixed. Moving this coefficient alone would spoil the fit.

One can change the constant coefficient while preserving every fitted level if the spacing correction can also depend on the masses. For example, replace $\omega_2$ in Eq.~(\ref{eq:spacing}) by
\begin{align}
 \omega_2(\tau)&=\omega_2+\Delta\omega
 \left(1-\frac{\tau}{\tau_{\rm D}}\right)
 \left(1-\frac{\tau}{\tau_{\rm C}}\right),\nonumber\\
 \Delta\omega&=-1.2-\omega_2 .
 \label{eq:spacingalt}
\end{align}
The coefficients of $1,\tau,\tau^2$ become $-1.200$, $0.443$, $-0.206$. The added term vanishes at both lattice inputs and the entire spacing term vanishes on the continuum trajectories. Hence the residuals and both assignments are unchanged. The penalty on coefficients can change. This construction establishes a degeneracy in an enlarged parametrization. The optimum of the mass-independent fit with a wider bound has yet to be determined.

\subsection{Changing the trace factor}
At fixed $\Oc$ parameters, Eq.~(\ref{eq:trace}) gives $f_\tau=1$ on D200 for any $\rho$ and $f_\tau=1-\rho$ on C103. Substitution in the C103 interaction gives the following values in GeV,
\begin{equation}
\begin{array}{c|rrr}
 \rho & 0.6 & 0.7 & 0.8\\\hline
 W_{11} & 0.177&-0.724&-1.624\\
 \lambda_{\max}(W_8)&-1.060&-0.800&0.297
\end{array}
 \label{eq:sens}
\end{equation}
The singlet violates the first inequality at 0.6 and the octet fails the second at 0.8. Since $W$ is affine in $\rho$, the allowed interval from these two tests alone is about $0.659\le\rho\le0.700$. The lower end comes from the singlet entry. At the upper end the larger octet eigenvalue reaches its limit with positive derivative. Its convexity excludes a second allowed interval. These numbers use fixed couplings and do not require a new pole search. The identity between signs on the two lines holds for any common $\rho$. Whether the different assignments survive a complete refit for other $\rho$ remains open.

\subsection{Location and resonance scans}
The twelve mass targets in Fig.~\ref{fig:scan}(a) are, in MeV,
\begin{align*}
 &(180,487),\ (185,494),\ (185,497),\\
 &(190,485),\ (190,487),\ (191,496),\\
 &(195,482),\ (195,499),\ (196,495),\\
 &(200,500),\ (202,491),\ (205,502).
\end{align*}
We combine six initial fits and eight further fits, taking the later result at the two repeated masses. The largest difference in $\chi^2_{14}$ at a repeated site is 0.0013. The two scans use $(18,12)$ and $(22,14)$ radial and angular nodes, respectively, with $\mathbf n^2\le22$. We triangulate the twelve pairs in MeV by the Delaunay construction. For the shading we interpolate the residual sum linearly on each triangle and subtract 14.84931. The convex hull has area $287.5\MeV^2$. The upper bound on the interpolated cost follows from its values at the vertices. (Using instead 12.90257 from the released fit with a spurious pole would give seven of twelve sites below a difference of four and $184.6\MeV^2$ after clipping, or $64\%$, ranging from $55\%$ to $72\%$ on omitting one site at a time.) The comparison of fifteen and twenty levels uses entries 1, 3, 4, 7, 8 and 12 of the list in row order.

For Fig.~\ref{fig:scan}(b) the imposed resonance at fraction $s=0.2,0.4,\ldots,1$ is
\begin{align}
 z_{\rm D}(s)={}&(1-s)(1481.109-36.511i)\MeV\nonumber\\
 &+s(1455-11.5i)\MeV.
\end{align}
The starting coordinate in this interpolation is the O resonance. The free point displayed on the right is the $\Oc$ result. At $s=0.2,0.4,0.6$ the extended pole counts vanish at the 64 mass inputs. At $s=0.8,1$ a nonreal pole appears already at $\bu_{\rm P}$.

\subsection{A second target for the double pole}
\label{app:second}
For each of the twelve common fits we evaluated $W$ at the C103 lattice spacing. In the order $(W_{11},\lambda_{\max}(W_8))$, the two that pass Eq.~(\ref{eq:extraC}) give $(-0.829,-0.914)\GeV$ at the target $(185,497)\MeV$ and $(-1.573,-0.877)\GeV$ at $(205,502)\MeV$. The other ten violate the octet condition. A direct count in the wider physical-sheet window at C103 finds a nonreal zero at only three of the twelve sites, $(195,482)$, $(190,485)$ and $(190,487)\MeV$. The inequalities are thus more restrictive than this numerical search. The result for $(190,485)\MeV$ refers to the original O fit, before imposing the inequalities.

For both passing targets the bounds on $Y$ leave room for a shift in columns 2 and 3. With $b=Y^TN$ we take $\bv$ parallel to $(0,b_3,-b_2,0)^T$ with the same norm as in Eq.~(\ref{eq:vec}). The vectors are $(0,0.376298,-0.656460,0)^T$ and $(0,0.272088,0.706051,0)^T$, respectively. This choice gives equal penalties and keeps every coefficient of $Y\pm N\bv^T$ within unity. At the first site the intervals between the critical heights are $25.48$--$25.65\MeV$ on \emph{Loop} and $26.86$--$27.05\MeV$ on \emph{Poly}. These intervals do not overlap.

At the second site the $22$-by-$14$ quadrature fit of Table~\ref{tab:coeff} gives a D200 pole at $(1481.6-32.9i)\MeV$. At the target the coupling difference is $0.01131\GeV^{-1}$ or $0.94\%$ of the common value. The four double poles of the perturbed interactions are
\begin{equation}
\setlength{\arraycolsep}{2.5pt}
\begin{array}{lcrrrr}
 & & m_{\pi *}&m_{K *}& z_* & h_*\\ \hline
\textit{Loop}&-&207.31&504.11&1433.3-39.7i&36.94\\
\textit{Loop}&+&203.21&500.41&1429.1-42.9i&31.75\\
\textit{Poly}&-&202.34&504.75&1427.9-41.4i&37.86\\
\textit{Poly}&+&198.39&500.81&1423.9-44.4i&32.17
\end{array}
\label{eq:secpaths}
\end{equation}
in MeV. Increasing the radial and angular orders from $(18,12)$ to $(26,16)$ changes each critical mass by less than $0.002\MeV$. On circles of radius $3\MeV$ about these zeros the full determinant winds twice and the exchange factor has zero winding. The absolute coefficient of $(z-z_*)^{-2}$ in $\Amp_{\ps,\ps}$ ranges from $1.68$ to $1.81\GeV^2$, using the dressed vertices of Appendix~\ref{app:dynbox}.

Using these locations, we drew the quadrilateral with vertices (in MeV)
\begin{align*}
 &(200,502.5),\quad(210,502.5),\\
 &(210,506.5),\quad(200,505.0).
\end{align*}
The quadrilateral lies inside the common single-hadron coverage, with a minimum margin of $0.41\MeV$. We go from $\bu_{\rm P}$ to the first vertex along a straight segment and retrace it after the circuit. For the displayed orientation we find $\nu=-1$ for the minus sign and zero for the plus sign on both maps. Reversing the loop and increasing the orders from $(16,10)$ to $(20,12)$ gives $+1$ and zero. The smallest sampled pole separation on the circuit exceeds $8.5\MeV$. The sign of the winding depends on the orientation of the local map in Eq.~(\ref{eq:sqrt}).

For the direct path in Eq.~(\ref{eq:path}) we take $h=34.5\MeV$, inside both intervals. The physical poles start at $(1373.6-118.8i)$ and $(1424.5-23.4i)\MeV$. The first collision with a conjugate pole occurs at $t=0.2713$ and 0.2613 on \emph{Loop}, or 0.2586 and 0.2492 on \emph{Poly}, in minus and plus order. The broad pole arrives first for the minus sign and second for the plus sign. Following the shallower real branch at each collision gives an octet at $1563.9\MeV$ and a singlet at $1608.0\MeV$ on \emph{Loop}, or $1563.2$ and $1607.2\MeV$ on \emph{Poly}, in order of arrival. We checked the zeros of the two representation blocks separately. Increasing the quadrature orders from $(16,10)$ to $(22,14)$ leaves the assignment unchanged and shifts the final energies by less than $0.001\MeV$.

The extended physical-sheet count for both signs vanishes on the original 64 inputs at orders $(18,12)$. At $(16,10)$ we repeated it on 30 inputs per map, including repetitions. These comprise the 17 points $t=j/16$ on the direct path, the four vertices and four edge midpoints, the three quarter divisions of the approach segment and the two coalescence masses. The sampling tests this particular construction without measuring the fraction of viable paths in the mass plane.

\subsection{Resampling}
For a conditional check we center the 800 measured shift fluctuations on the prediction of O at fixed masses. Each repetition retains the physical observables, C103, regularization and double-pole target. We start at the fitted parameters and impose the constraints again. We restore feasibility by a local projection after solving with the energy expansion, accepting maximum scaled equality and inequality errors of $10^{-5}$ and $10^{-6}$. All 800 fits pass. The median $\chi^2_{14}$ is 10.91 with 5th and 95th percentiles 5.44 and 19.89. For twenty levels the corresponding numbers are 13.15, 6.78 and 23.28. The observed residuals are reached or exceeded in 132 and 130 fits, respectively.

Repeating the test for $\Oc$ on 64 matched rows gives medians of 10.86 and 13.20, with 11 and 10 values reaching or exceeding the observed costs. These fits condition on the target and the level selection. We did not repeat the physical-sheet search for each row.

We also vary the pion and kaon masses and all four baryon masses on the same 800 rows as the spectrum. In this test we hold the couplings fixed. We expand the smooth box matrices through second order, including mixed derivatives, and find the roots again. On eight test rows the largest difference from recalculating the sums was $0.046\MeV$ for the twenty levels. Using this residual covariance for $\Oc$ gives $\chi^2_{14}=16.26$ and $\chi^2_{20}=19.57$.

\section{Four levels and a double pole at D200}
\label{app:four}
\subsection{What can four energies exclude?}
For a double zero imposed at the D200 masses and spacing with the virtual pole released, the calculation with explicit exchange in Sec.~\ref{sec:one} gives $z_*=(1411.3-68.1i)\MeV$ and
\begin{equation}
 (\chi^2_4,\chi^2_{14},\chi^2_{20})=(3.29,30.78,33.02).
 \label{eq:fixed}
\end{equation}
We take the first level above the lowest free $\ps$ energy in each of the four momentum sectors. For comparison, the same levels give $\chi^2_4=2.19$ in $\Oc$. All four energies lie near the $\kb$ threshold. The remaining levels account for most of the cost in Eq.~(\ref{eq:fixed}).

In a more restrictive two-body calculation, coalescence in a specified energy range costs $\chi_4^2>24$ at the central inputs. The assumptions concern the inverse reduced $K$ matrix $J(E)$ for the two light channels after eliminating $\eta\Lambda$ and $K\Xi$. We subtract a specified background and assume the remaining left-hand spectral weight is negative semidefinite, the right-hand weight is positive semidefinite and the gap is free of poles. The real constant and slope remain free. Under these conditions we obtain
\begin{align}
 \chi^2_{14}\ge\chi^2_4&>24,\label{eq:four}\\
 1425\le\re z_*/\mathrm{MeV}&\le1433,\nonumber\\
 32.8\le-\im z_*/\mathrm{MeV}&\le35.2.\nonumber
\end{align}
The interval contains the coalescences of the contact model in Table~\ref{tab:ct}. The example in Eq.~(\ref{eq:fixed}) and the double poles of Table~\ref{tab:exchange} lie outside it and use a different box equation.

The sign assumption has a direct physical test. A term with spectral density $R(s)$ and denominator $E-s$ gives $\im J(s+i0)=-\pi R(s)$. The assumed left-hand sign would require a positive semidefinite imaginary part. Including crossed octet exchange in a chiral interaction gives eigenvalues $(-132,134)\MeV$ at $1250\MeV$ for parameter set 16 with the D200 decay constants \cite{Pitt,file}. At $1360\MeV$ the closed $\eta\Lambda$ channel alone generates an eigenvalue of $-11.8\MeV$. The cut must therefore be included explicitly before imposing the sign on what remains.

Even then the size and shape of the allowed cut matter. Varying its weight in the example below gives $\chi^2_4=23.99$ at $(1425.11-34.85i)\MeV$ with no extra physical-sheet pole in the tested region. The central bound also has limited stability in a separate resampling test. For each accepted pair of contact fits we compare a pointwise lower bound at its own double-pole energy with that fit's fourteen-level cost. The bound exceeds the cost on both mass interpolations in 280 of 616 D200 pairs and 246 of 538 pairs when other inputs also vary.\footnote{The comparison uses a different pole energy for each pair. These counts therefore concern the two fitted costs, whereas Eq.~(\ref{eq:four}) uses the fixed threshold 24.}

\subsection{Inverse amplitude and box equation}
For the bound we use a two-channel $S$-wave box \cite{Lu,FV,BoxK,Bb}. On the sheet across $\ps$ the inverse scattering amplitude is
\begin{align}
 \mathcal F(E)&=J(E)+f(E),\quad f=\diag(-k_1,k_2),\nonumber\\
 k_i(E)&=\frac{\sqrt{E_{\mathrm{th},i}^2-E^2}\sqrt{E^2-(M_i-m_i)^2}}{2E}.
\end{align}
Both square roots are positive between the pseudothreshold and threshold. The physical sheet has $f=\diag(k_1,k_2)$. For real $e$ the box equation is $\det[J(e)-\cB(e)]=0$, with
\begin{equation}
 \pi\gamma L\,\cB_i(e)=
 \lim_{R\to\infty}\left[\sum_{|\mathbf r|<R}
 \frac{1}{\mathbf r^2-(q_i L/2\pi)^2}-4\pi\gamma R\right].
\end{equation}
Here $\mathbf r=\widehat\gamma^{-1}(\mathbf n-\alpha_i\mathbf n_{P})$, $\alpha_i=(e^2+m_i^2-M_i^2)/(2e^2)$ and $\gamma^2=1+\mathbf P^2/e^2$. The inverse boost divides the parallel component by $\gamma$.

Write the reduced inverse as a specified background plus a residual,
\begin{equation}
 J(E)=Q(E)+A+B(E-x)+\int\frac{\dd R(s)}{E-s}.
 \label{eq:disp}
\end{equation}
The real symmetric matrices $A,B$ are unrestricted. The integral may be twice subtracted since real affine functions drop out below. We require $\dd R\preceq0$ for $s<1375.5\MeV$, $\dd R\succeq0$ for $s>E_{\mathrm{th},2}$ and no weight in between. These signs apply to all real channel combinations. We assume continuity and real symmetry in the gap. At the lowest free $\ps$ pole $e_f$ in each frame we require $J_{22}(e_f)>\cB_2(e_f)$. Then $J-\cB$ starts positive definite just above $e_f$. We test the first zero above that pole in each frame.

\subsection{Eliminating the constant and slope}
At a rank-one double zero $z=x-iy$ with $y>0$ the null vector $v$ satisfies $\mathcal F(z)v=0$ and $v^T\mathcal F'(z)v=0$. The second relation follows by differentiating the determinant. Put $D=Q+f$ and form the two matrices
\begin{align}
 H(e)&=Q(e)-\cB(e)-\re D(z)
             +\frac{e-x}{y}\im D(z),\nonumber\\
 Z(e)&=Q(e)-\cB(e)-D(z)-(e-z)D'(z).
\end{align}
For $M=J(e)-\cB(e)$, subtracting the pole equations gives
\begin{align}
 v^\dagger(M-H)v
   &=\int\frac{|e-z|^2}{|z-s|^2}
                  \frac{v^\dagger\dd R(s)v}{e-s},\nonumber\\
 v^T(M-Z)v
   &=\int\frac{(e-z)^2}{(z-s)^2}
                  \frac{v^T\dd R(s)v}{e-s}.
 \label{eq:cancel}
\end{align}
The first integral is nonpositive. The absolute value of the second is at most the magnitude of the first. Hence
\begin{equation}
 v^\dagger Mv-|v^TMv|\le v^\dagger Hv-|v^TZv|.
 \label{eq:test}
\end{equation}
The left side is twice the smaller eigenvalue of $P^TMP$ for $P=(\re v,\im v)$. A negative right side therefore puts the first crossing below $e$.

For each $v$ take upper limits $e_i$ on the four levels by this test. For any vector $a$ with $a_i\ge0$, completing the square gives
\begin{equation}
 \chi^2_4\ge 2a^T(E^{\rm lat}-e)-a^T(\SigE)_{44}a .
 \label{eq:dual}
\end{equation}
A zero weight removes that frame from the test. A correlated quadratic form cannot decrease on adding the other ten levels.

\subsection{Backgrounds}
The background $Q$ is a convex combination with energy-independent weights. The nine components are zero, two contact inverses, three chiral inverses $J_\chi$ and the three corresponding cut integrals
\begin{equation}
 Q_{\rm cut}(E)=-\frac1\pi\int_{1\GeV}^{E_c}
               \frac{\im J_\chi(s+i0)}{E-s}\,\dd s,
\end{equation}
with $E_c=\sqrt{M_\Lambda^2+2m_\eta^2}$. Only the residual integral in Eq.~(\ref{eq:disp}) is subject to the sign condition. For the light and heavy channel pairs $l,h$, we use
\begin{align}
 V_{\rm eff}&=V_{ll}+V_{lh}(1-G_hV_{hh})^{-1}G_hV_{hl},
 \nonumber\\
 J_\chi&=8\pi E\,(G_l-V_{\rm eff}^{-1})-\diag(k_1,k_2).
 \label{eq:red}
\end{align}
The same formula applies to the contact inverses. It eliminates the heavy channels in infinite volume.

For the chiral terms we use the leading interaction and two sets of couplings from the public files of Ref.~\cite{file}. To the Weinberg--Tomozawa and second-order bracket in Eq.~(\ref{eq:interaction}), written in the $S_b$ phases, add the direct and crossed terms \cite{BNW,Pitt}
\begin{align}
 v^s_{ij}&=\frac{S_i S_j(E-M_i)(E-M_j)}{12(E+M_\Lambda)},\nonumber\\
 v^u_{ij}&=-\sum_a\frac{U_{aij}}{12}
 \big\{E+M_a-P_aL_a\nonumber\\
 &\qquad+P_a(E+M_a-M_i-M_j-A_aL_a)g_a\big\},
 \label{eq:born}
\end{align}
where $P_a=(M_i+M_a)(M_j+M_a)$ and the common factor $\sqrt{n_i n_j}/(f_i f_j)$ multiplies both terms. For the direct term projection onto the $S$ wave cancels $E-M_\Lambda$ from $E^2-M_\Lambda^2$. Here $S_i$ denotes a direct-channel coupling. Suppressing subscripts on $D_A,F_A$, we find
\begin{align}
 S=&\big(2\sqrt3 D,-\sqrt2(D+3F),-2D,\nonumber\\
   &\qquad\sqrt2(-D+3F)\big)^T .
\end{align}
Below threshold put $E_{Bi}=E-e_i$ and
\begin{align}
 A_a&=E^2+M_a^2-m_i^2-m_j^2-2E_{Bi}E_{Bj},\nonumber\\
 b&=2\sqrt{q_i^2q_j^2},\quad
 L_a=\frac{E+M_i+M_j-M_a}{2n_i n_j},\nonumber\\
 g_a&=\frac1{2b}\log\frac{A_a-b}{A_a+b}.
 \label{eq:glog}
\end{align}
On the upper rim of the cuts used here $\im g_a=\pi/(2b)$. We retain the logarithm throughout each cut. The leading interaction has zero contact coefficients $b_0,b_D,b_F,d_1,\ldots,d_4$. For the two other sets these seven entries in $\GeV^{-1}$ are
\begin{align}
 16:\quad&(-0.373900,0.059204,-0.300769,\nonumber\\
 &-0.258447,0.041100,0.027603,-0.403741),\nonumber\\
 12:\quad&(-0.875002,0.052185,-0.340375,\nonumber\\
 &1.201482,-0.175399,-0.454785,0.149164).
\end{align}
The numbered sets refer to the files of Ref.~\cite{file}. The LO kernel retains the axial couplings with all seven contact couplings zero. For LO and 16 we use $G_j(M_N)=0$. For 12 we match the threshold value to
\begin{equation}
 G_j(T_j)=-\frac{m_j\operatorname{arsinh}(\Lambda/m_j)
 +M_j\operatorname{arsinh}(\Lambda/M_j)}{8\pi^2 T_j},
\end{equation}
where $\Lambda=421.973\MeV$. The reference decay constants for the pion, kaon and $\eta$ are 93.153, 108.230 and $121.099\MeV$, respectively \cite{Pitt,file}. Adding the six chiral backgrounds evaluated with the D200 decay constants in Table~\ref{tab:mass} preserves the bound. For the contact inverses we use Eq.~(\ref{eq:interaction}) at D200, including the spacing term in $\bd$ (Table~\ref{tab:ct}). We use common phases for all components of $Q$.

\subsection{Numerical test of the inequality}
We cover $v=(1,u)^T$ and $(u,1)^T$ on $|\re u|,|\im u|\le1$. On each square a sufficient test is $v^\dagger Hv-\re(\phi\,v^TZv)<0$ for some $|\phi|\le1$. We use the same $\phi$ for all background components and corners of a target-energy cell at a given trial energy. The test is affine in the mixture weights and quadratic in the two components of $u$. We bound the quadratic over the square and subdivide as needed. The trial grid from 1415 to $1465\MeV$ has spacing $0.1\MeV$ for the nine components and $0.02\MeV$ for the enlarged set. The grid restricts the test energies, leaving the roots continuous.

We bound the interpolation error over a cell of widths $\Delta x,\Delta y$ by
\begin{equation}
 \tfrac18\sum_{ij}\sum_{\alpha=x,y}|v_i v_j|
   \big(\sup|H_{ij,\alpha\alpha}|+
        \sup|Z_{ij,\alpha\alpha}|\big)(\Delta\alpha)^2 .
\end{equation}
The nine-component calculation uses seven cells. The derivative bounds follow from a degree-20 expansion around $(1429-34i)\MeV$ with a Cauchy remainder on a $20\MeV$ circle. The largest sum of derivative bounds is $320\GeV^{-1}$ for these components. We use ball arithmetic \cite{Arb}, box entry errors below $10^{-6}\MeV$ and nonnegative weights rounded to $10^{-5}\MeV^{-1}$ in Eq.~(\ref{eq:dual}). Including the volume dependence of the two heavy loops reduces the nine-component bound to 23.5.

\begin{table}[t]
\caption{Two-body contact fits for the four-level check. Units are $\GeV^{-1}$ for $\bd$ and $\GeV^{-3}$ otherwise. The fixed fit imposes a double pole at $(205,503)\MeV$ on \emph{Loop}.}
\label{tab:ct}
\begin{ruledtabular}
\setlength{\tabcolsep}{2.2pt}
\begin{tabular}{llrrrr}
Fit&&1&2&3&4\\\hline
Fixed&$\bd$&$-0.72111$&$-0.19775$&$0.00872$&$-0.82381$\\
&$\boldsymbol h$&$1.04165$&$0.66626$&$-0.58985$&$-0.62828$\\
&$\boldsymbol\ell$&$-0.08981$&$0.20629$&$0.08974$&$0.19167$\\
&$\boldsymbol c$&$0.58323$&$0.72514$&$-0.51394$&$0.65667$\\\hline
Released&$\bd$&$-0.61677$&$-0.07412$&$-0.20548$&$-0.57749$\\
&$\boldsymbol h$&$0.27046$&$0.24594$&$0.28977$&$-0.40454$\\
&$\boldsymbol\ell$&$-0.09944$&$0.01493$&$-0.49413$&$-0.10375$\\
&$\boldsymbol c$&$-0.10430$&$-1.01762$&$0.96490$&$0.21367$\\
\end{tabular}
\end{ruledtabular}
\end{table}

\subsection{Changing the left-hand weight}
For a different cut use Eq.~(\ref{eq:red}) with the first decay-constant set and the following chiral parameters in GeV units,
\begin{align}
 (b_0,b_D,b_F)&=(-0.261599,0.058757,-0.202004),\nonumber\\
 \bd^T&=(0.340271,-0.160880,\nonumber\\
 &\hspace{10mm}-0.526437,0.233958),
 \nonumber\\
 16\pi^2G_j(M_N)&=(0.249,-1,1,-0.109)_j .
\end{align}
Keep only $Q=\lambda Q_{\rm cut}$ as background. At $z=(1425.11-34.85i)\MeV$ the bound 24 holds for $0\le\lambda\le0.378$. At 0.385 use $v=(1,2.20476-0.69358i)^T$ with a purely affine residual. The equation $v^T[B+D'(z)]v=0$ and the imaginary part of $v^\dagger\mathcal F(z)v=0$ fix $B$. The real and imaginary parts of $\mathcal F(z)v=0$ then fix $A$. The four energies are $1423.759$, $1434.186$, $1443.051$ and $1450.432\MeV$. They give $\chi^2_4=23.99$. The reduced inverse is regular in the gap, and the physical sheet has no extra pole for $1375.5\le\re E/\mathrm{MeV}\le1540$ and $|\im E|\le150\MeV$.

\subsection{Contact-model comparisons}
The two contact fits use the physical inputs and C103 energies of Appendix~\ref{app:fit}, fourteen D200 levels and two prescribed D200 poles at $1392$ and $1466-16i$ MeV. The fixed and released fits in Table~\ref{tab:ct} give $\chi^2_{14}=21.97$ and 14.44, respectively. The common part of the fixed contact fit is specified away from D200 by the first four rows of Eq.~(\ref{eq:y}),
\begin{equation*}
 \setlength{\arraycolsep}{3.3pt}
 Y_{1:4}=\begin{pmatrix}
 -.93365&-.60398&-.32165&-1\\
 1&1&1&.93918\\
 -.14279&-.52272&-.17841&-.03921\\
 -1&.28204&-.73067&-1
 \end{pmatrix}.
\end{equation*}
The spacing vector is $(1,-1,-0.41193,0.6994)^T$. In the fixed fit the vector $\bv=(0,-0.35,-0.237931,0)^T$ gives critical heights $34.24,36.71\MeV$ on \emph{Loop} and $35.05,37.76\MeV$ on \emph{Poly}. At $h=36\MeV$ the broad pole reaches the singlet for the minus sign and an octet for the plus sign. Replacing the plus vector by $(-0.289085,0.268783,-0.679901,-0.959758)^T$ reverses this last assignment. At $(270,515)\MeV$ the four levels in Sec.~\ref{sec:forecast} have indices 1,2 at $4$ fm and 0,2 at $5.5$ fm, counted from zero.

Two other kernels provide a check on the local exchange. For the contacts of Ref.~\cite{Guo} with $\bd_{\rm ref}$ and the mean of $f_\pi,f_K,f_8$, the winding is $-1$ around $(212.03,447.70)\MeV$ on \emph{Loop}. A Weinberg--Tomozawa calculation with fixed subtractions \cite{Jido,ORB} gives $+1$ around $(143.71,228.04)\MeV$. Here $f=1.123\times92.4\MeV$ and the subtraction constants at $630\MeV$ are $-2$, $-1.84$, $-2.25$ and $-2.67$ in channel order. Both tests use squares with half-side $0.2\MeV$. Both squares lie outside the common single-hadron coverage, so these examples test only the local permutation.

The pointwise test under resampling uses the contact inverse on each row as background. D200 masses and levels vary together. The mixed sample also varies the C103 levels with their reported covariance, the seven experimental inputs independently and the single-hadron weights by ensemble. Each test starts with 800 rows. Numerical convergence and the coefficient bounds for both signs leave 616 and 538 pairs, respectively. We impose the energy of the minus coalescence at D200 on each mass interpolation, retaining the central shift covariance. An incomplete inequality is inconclusive.

\makeatletter
\let\auto@bib@innerbib\@empty
\makeatother
\begingroup
\renewcommand{\bibfont}{\fontsize{9}{10.2}\selectfont\raggedright}

\endgroup
\end{document}